\documentclass[11pt,a4paper]{article}
\usepackage[T1]{fontenc}
\usepackage[utf8]{inputenc}
\usepackage{lmodern}
\usepackage{amsmath,amssymb,amsthm}
\usepackage{booktabs}
\usepackage{array}
\usepackage{enumitem}
\usepackage[a4paper,margin=2.5cm]{geometry}
\usepackage{microtype}
\usepackage[numbers,sort]{natbib}
\usepackage[colorlinks=true,linkcolor=blue!50!black,citecolor=blue!50!black,urlcolor=blue!50!black]{hyperref}
\usepackage{xcolor}
\usepackage{graphicx}
\newcommand{\E}{\mathbb E}
\newcommand{\Es}{\mathbb E_*}
\newcommand{\Prob}{\mathbb P}
\newcommand{\av}[1]{\left\langle #1\right\rangle}
\newcommand{\ind}{\mathbf 1}
\newcommand{\dd}{\mathrm d}
\newcommand{\eps}{\varepsilon}
\DeclareMathOperator{\Var}{Var}
\DeclareMathOperator{\Cov}{Cov}
\DeclareMathOperator{\sech}{sech}
\DeclareMathOperator{\tr}{tr}
\newcommand{\spG}{\mathcal G}
\newcommand{\spD}{\mathcal D}
\newcommand{\spX}{\mathcal X}
\newcommand{\spA}{\mathsf A}
\newcommand{\spC}{\mathsf C}

\newtheorem{theorem}{Theorem}
\newtheorem{lemma}{Lemma}
\newcounter{block}

\newcommand{\lemmasof}[1]{\setcounter{block}{#1}\setcounter{lemma}{0}}

\newenvironment{recall}[1]{\begin{trivlist}\item[\hskip\labelsep\textbf{#1}]\itshape}{\end{trivlist}}
\newcommand{\beginproof}[1]{\par\medskip\noindent\textbf{Begin of the proof of #1.}\par\nopagebreak\smallskip}
\newcommand{\finishproof}[1]{\par\smallskip\noindent\textbf{End of the proof of #1.}\hfill\(\square\)\par\medskip}
\newcommand{\say}[1]{\par\smallskip\noindent\textbf{\boldmath #1}\par\smallskip}
\newcommand{\pic}[4]{\begin{figure}[htb]\centering\includegraphics[width=#1\textwidth]{figures/#2.pdf}\caption{#3}\label{#4}\end{figure}}

\numberwithin{equation}{section}
\allowdisplaybreaks[2]
\title{Replica symmetry breaking in long-range spin glasses:\\
the Dyson hierarchical model and the one-dimensional ring,\\
with and without a random field}
\author{Silvio Franz$^{1,2}$, Giorgio Parisi$^{3,4}$ and Federico Ricci-Tersenghi$^{4,3}$\\[6pt]
\small $^1$ Dipartimento di Matematica e Fisica ``Ennio De Giorgi'', Università del Salento,\\ 
\small INFN Sez. Lecce and CNR Nanotec Lecce unit,\\
\small Via per Arnesano, Lecce, 73100, Italy\\
\small $^2$ Universit\'e Paris-Saclay, CNRS, LPTMS, 91405 Orsay, France\\
\small $^3$ International Research Center of Complexity Sciences, Hangzhou International\\
\small Innovation Institute, Beihang University, Hangzhou 311115, China\\
\small $^4$ Dipartimento di Fisica, Sapienza Universit\`a di Roma, CNR-Nanotec, Rome Unit,\\
\small and INFN, Sezione di Roma 1, 00185 Rome, Italy}
\date{\today}

\begin{document}
\maketitle

\begin{abstract}
\noindent
We study two Ising spin glasses in which the couplings are Gaussian and decay with the distance: the Dyson hierarchical model and the one-dimensional ring of Kotliar, Anderson and Stein. The coupling variance at distance $r$ is $r^{-\rho}$. There is also a Gaussian random field of strength $H$, which may be zero. We consider the full range $1<\rho<2$, both where the critical behavior at $H=0$ is believed to be of the mean-field type ($\rho<4/3$) and where it is not ($\rho>4/3$). We prove that at low temperature the overlap of two replicas $q$ fluctuates in the infinite-volume limit, in zero field and in a field: for any $H_\text{max}$, if $0\le H\le H_\text{max}$ and $T$ is small enough, the variance of the squared overlap and the average thermal variance of $|q|$ stay between two positive multiples of $T$, uniformly in the volume. The region with fluctuations extends to fields that grow at least as a positive power of $1/T$ when the temperature goes to zero; fields larger than a constant times $1/T$ destroy the fluctuations, and so does a high temperature. 

\end{abstract}

\tableofcontents

\section{Introduction}\label{sec:intro}

\subsection{Why replica symmetry breaking is important}

Let us consider a simple question. Consider a disordered magnet, and make two copies of it. The impurities are in the same positions in both copies, but the spins in the two copies are thermalized independently. How similar are the two configurations of spins?

If the system has only one equilibrium state, the answer is simple. The similarity is a number that does not depend on the pair of configurations, except for fluctuations that vanish as the volume goes to infinity. In a spin glass the situation may be different. There may be many equilibrium states, and the similarity of the two copies depends on the states in which the two copies are.

This is exactly what happens in the mean-field theory of spin glasses. The model was introduced by Sherrington and Kirkpatrick (SK) \cite{SK} as the soluble version of the Edwards-Anderson model \cite{EA}. The solution \cite{Parisi79, Parisi} was firstly based on the replica method. One introduces $n$ identical copies of the system, the replicas; one computes for integer $n$ and at the end one sends $n$ to zero. The replicas are equivalent: the theory is symmetric under their permutations. In the low-temperature phase this symmetry is spontaneously broken. The physical meaning of this breaking became clear later \cite{Parisi83, MPSTV}. We define the overlap of two configurations
\begin{equation}
q_{12}=\frac1N\sum_{i=0}^{N-1}\sigma^1_i\sigma^2_i ,
\end{equation}
and we call $P(q)$ its probability distribution, averaged over the disorder. Replica symmetry is broken if $P(|q|)$ is not concentrated at one point (at zero magnetic field, time-reversal symmetry is present: $P(q)=P(-q)$).

Replica symmetry breaking (RSB) is important for at least three reasons.
\begin{itemize}
\item It is a new way in which a system can order. When RSB is not present different phases coexist only at special values of the parameters according the Gibb's rule. In the RSB phase many equilibrium states are present in a whole region of temperature and magnetic field, without tuning any parameter.
\item It has observable consequences: two different susceptibilities, slow dynamics and aging, large differences in the response among samples, and sensitivity to small perturbations. Indeed system's response to an external field differs depending on whether it must remain in the same state or can jump to other states.
\item The same ideas are useful in many other problems: structural glasses and jamming, optimization, constraint satisfaction and neural networks \cite{MPV, ParisiNobel, Far}.
\end{itemize}

We use the term \emph{free-energy} for \(\E\log Z\) and \emph{free-energy per spin} for \(N^{-1}\E\log Z\). The latter equals \(-\beta\) times the conventional thermodynamic free-energy per spin. In the SK model, the RSB theory is now a theorem. Guerra \cite{Guerra} proved that the RSB formula is an upper bound on the limiting free-energy per spin, and Talagrand \cite{Talagrand} proved that it gives exactly the free-energy; Panchenko \cite{Panchenko} gave a much simpler proof that also establishes the ultrametric structure. In the SK model there is no notion of a distance between spins: each spin interacts with all the others with the same strength. The crucial question is whether RSB is still present in systems where the distance matters.

This question has been discussed for more than forty years. In the droplet picture \cite{FisherHuse} the low-temperature phase of the three-dimensional Edwards-Anderson model has only two states, which differ by the reversal of all the spins; in the mean-field picture there are many states. The numerical simulations \cite{Janus} can reach only a limited range of sizes, and the interpretation of the data is often controversial. The question is particularly sharp in a magnetic field. In the SK model there is a transition also in a field, on the de Almeida-Thouless (dAT) line \cite{AT}: below this line replica symmetry is broken, although there is no symmetry of the Hamiltonian that can be broken. In the droplet picture, any field, no matter how small, destroys the spin glass phase. A phase transition in a field is thus one of the clearest signatures of RSB.

It is therefore useful to have models that are not mean-field models, where one can prove that replica symmetry is broken. This is the subject of the present paper.

\subsection{The two models}

We consider two models in which each spin interacts with all the others, but the interaction strength decreases as a power of the distance.

\paragraph{The one-dimensional long-range model.} The spins are on a ring, and the coupling between two spins at distance $r$ is a function of the distance. In the original ferromagnetic model introduced by Kac and Thompson, the coupling decreases as $r^{-\rho}$. The spin glass version was introduced by Kotliar, Anderson and Stein (KAS) \cite{KAS}: the coupling between two spins is a Gaussian random variable with variance $r^{-\rho}$. One changes the exponent $\rho$. Generally speaking, the model mimics what happens when one changes the dimension of a short-range model. It is usally believed that for the spin glass model
\begin{itemize}
\item For $\rho<1$ the sum of the variances of the couplings of one spin diverges with the volume: the couplings must be rescaled, as in the SK model and the thermodynamics is indeed the same of the SK model.
\item For $1<\rho<4/3$ the thermodynamic limit exists without rescaling, and the critical behavior at zero magnetic field is that of mean-field theory.
\item For $4/3<\rho<2$ the critical behavior at zero magnetic field is not that of mean-field theory. A rough correspondence with the short-range models is given by the effective dimension $D_{\rm eff}=2/(\rho-1)$, which goes from $D_{\rm eff}=6$, the upper critical dimension, to $D_{\rm eff}=2$ \cite{Banos, Angelini}. More accurate definition of $D_{\rm eff}=2/(\rho-1)$ are possible.
\end{itemize}
The model is one-dimensional, so that one can simulate systems of large linear size. For this reason, it has been studied extensively \cite{KY, Leuzzi08, KLY, LPRR, JRY}, especially in the dilute version that we do not study here (a paper on this case is in preparation \cite{diluted}). In the literature one often uses the notation $\sigma=\rho/2$: the point $\rho=4/3$ becomes $\sigma=2/3$. The critical behavior of the model in magnetic fields has been the subject of much controversy, especially regarding the existence of the low-temperature phase.

\paragraph{The Dyson hierarchical model.} The history of the model is very interesting. In 1971, Dyson introduced this construction for the ferromagnet \cite{Dyson} as a proxy for the long-range model. One starts with single spins, couples them in pairs, then couples the pairs in groups of four, and so on. The coupling strength decreases at each step. The distance of two spins is the size of the smallest group that contains both; one could consider this model as a one-dimensional model where the distance is defined in an appropriate (dyadic) way.  The geometry is simpler than that of the ring, but the decay with distance is the same: the advantage of the model is that a simple recursion equation can be written in closed form and studied effectively, at least in the ferromagnetic case. The hierarchical model plays a special role in the theory of critical phenomena: Wilson \cite{Wilson} rediscovered it in 1971 because his renormalization group transformation was very similar to the one valid in the hierarchical model. In 1972, Baker \cite{Baker} realized the similarity of the two models, and finally in 1973  Bleher and Sinai \cite{BleherSinai} presented a rigorous approach to the model: it was the first model where all the machinery of the renormalization group and the $\eps$ expansion could be proved to be correct.  The spin glass version was introduced in \cite{FJP}. It is probably the simplest model beyond mean-field where one can study how two halves of a system influence each other: this was the starting point of our recent work on overlap locking \cite{FPR, CP}. At the rigorous level, the Guerra interpolation method was used to prove the existence of free-energy and mean-field bounds in \cite{CastellanaBarraGuerra}.

\medskip
Summarizing, the one-dimensional long-range model is a proxy for the short-range model in dimensions greater than 1, and the hierarchical model is a proxy for both the one-dimensional long-range model and the short-range model.

In both models, in the spin-glass case, we add a random field: at each site there is an independent Gaussian field with standard deviation $H$.  For these models, the presence of a transition in a field is disputed. For example, simulations of diluted versions of the ring gave different conclusions outside the mean-field region: no transition in a field according to \cite{KLY}, a transition according to \cite{LPRR}. The interaction graphs of these simulations are not those that we study here, and this difference must be kept in mind in comparing the ranges of the field.

\subsection{What we prove}

Our starting point is a recent manuscript by one of us \cite{locking}. It establishes the existence of a low temperature phase with RSB for the spin glass model in zero field for $1<\rho<2$. In a field, it controls the fluctuations of the squared overlap for $0<H\le H_\text{max}$ and $1<\rho\le4/3+\eta(H_\text{max})$, with some $\eta(H_\text{max})>0$. 
A recent preprint \cite{OkuyamaOhzeki} also provides an independent proof of a phase transition in zero field in the $D$-dimensional versions of the models, without proving the presence of RSB at low temperature.

Here we look at $D=1$ and cover the full range $1<\rho<2$ both in zero field and in a field, controlling the fluctuations \emph{inside} a sample. For a centered Gaussian field in the SK model, de Almeida and Thouless \cite{AT} identified the line separating the replica-symmetric and RSB solutions of the variational problem, and \cite{Chen} proved the correctness of the dAT critical line.

We use the following definition: \emph{replica symmetry is broken if the overlap does not concentrate on one value when the volume goes to infinity}. In zero field, the overlap changes sign when we reverse all the spins of one replica, so we must look at $|q_{12}|$ or at $q_{12}^2$ ; $q_{12}$ is the standard overlap $q$, we have added the subscript 12 for using the case we have many overlaps among many replicas (we use the notation of \cite{P98}). A direct experiment uses four replicas of the same sample: one takes two independent pairs, comparing $|q_{12}|$ with $|q_{34}|$. 

The main results are the following.
\begin{itemize}
\item \emph{Fluctuations at low temperature.} This is the main unexpected results.  In both models, for each $1<\rho<2$ and any $H_\text{max}$, at low temperature and for all $0\le H\le H_\text{max}$
\begin{equation}
\frac a8\,T\ \le\ \E\left[\av{q_{12}^2}-\av{|q_{12}|}^2\right]\ \le\ C\,T ,
\end{equation}
where $\av{\cdot}$ is the thermal average in one sample and $\E$ is the average over the disorder. The bounds hold for all large volumes with appropriate constant $a$ and $C$, with a volume threshold that does not depend on $T$ (Theorem~\ref{thm:dense}).  The function $P(q)$ is not trival at low temperature both in field and without field, and RSB hold. The vanishing of the fluctuation linearly we $T$ is exactly what we do expect from PaT scaling. 
\item \emph{No fluctuations at high temperature or in a strong field.} In this region the variance of the overlap is $O(1/N)$ (Theorem~\ref{thm:high}).  This is what everybody expected, the high temperature phase is trivial
\item \emph{Large fields.} When $T\to0$, the fluctuations are present up to fields that grow at least as a positive power of $1/T$ (Theorem~\ref{thm:high}; Theorem~\ref{thm:rate} has an explicit exponent for $\rho<4/3$). They are absent for $H$ larger than a constant times $1/T$ (Theorem~\ref{thm:high}). The divergence of the dAT line at low temperature disappear in the diluited couterpart \cite{diluted}.
\end{itemize}

We stress what we do not prove. We do not compute the function $P(q)$. We do not prove ultrametricity, and we cannot distinguish a breaking with one step from a continuous one. We do not prove that there is only one transition line, or that the fluctuations are monotonic in $H$ or in $T$. The constants depend on $\rho$ and they are far from optimal. The random field must be Gaussian: a uniform field is outside our assumptions. The results are for one-dimensional long-range models, not for the three-dimensional Edwards-Anderson model. We have no information on the phase boundary and on the critical exponents. In contrast, we will treat the diluted model, for which simulations are simpler, in a paper in preparation \cite{diluted}.

The results are surprising: not only is there an RSB phase in the model for all $\rho<2$ at zero magnetic field, but the RSB phase also extends to small fields in the same range of $\rho$. This is an expected result because it was a widely held belief that the lower critical dimension at zero field and in a field were different

Our results can be, at least in part, summarized in the plot in the $T-H$ plane shown in Figure~\ref{fig:phase} displaying qualitatively what we can prove about the phase diagram of the models. 
\pic{0.78}{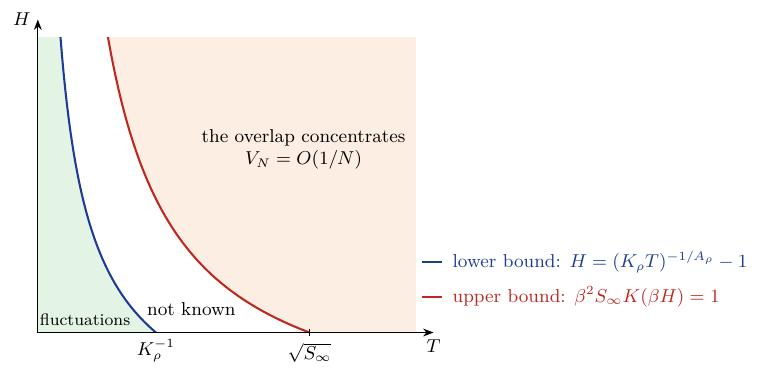}{What we know in the plane of temperature and field. In the green region the overlap fluctuates in the large $N$ limit; in the orange region it concentrates. In the white region we have no result. The figure is schematic: the constants and the exponent have been chosen only for the drawing.}{fig:phase}

As the reader can easily guess, the complexity of the proof goes far beyond our ability to follow all the details, and we believe that this is the situation for most physicists. We obtained the proof by interacting with Astra 6.3, and we wrote the paper with the help of Fable 5.2 and revised it manually. We are confident that the proof is correct: we have a Lean proof of the paper (The Lean 4 formalization, including the source files, verification scripts and axiom audits is available at the Zenodo archive \cite{zenodo}) that we verified to be correct using Lake with the paranoid option. Astra, Fable, and Neon verified the alignment of the Lean proof with the statements in the paper.

We decided to publish the paper based on the following consideration:
\begin{itemize}
    \item We hope that people smarter than we are can understand the proof details and simplify them.
    \item Some of the new techniques introduced may be useful in different contexts, maybe for finite-dimensional spin glasses.
    \item Given the existence of a transition in a field for values of $\rho<2$, it would be interesting to see which are the correct numerical techniques that can expose the existence of the RSB phase at $\rho$ not far from 2: the same techniques could be eventually used to prove or disprove the existence of RSB in three dimensions in a field. 
    \item Last, but not least, this paper, with the companion paper on the dilute version \cite{diluted}, should close the controversy on the existence of an RSB phase in long-range one-dimensional models.
\end{itemize}

\subsection{Plan of the paper}

The paper can be read at three levels. In Section~\ref{sec:models} we define the models, and in Section~\ref{sec:results} we state the three theorems. Section~\ref{sec:summary} summarizes the proof. Section~\ref{sec:schematic} explains, schematically and with the help of some pictures, how the theorems are proved.

Sections~\ref{sec:proofone} to~\ref{sec:rate} contain the proofs, one theorem after the other, in the logical order. In each of these sections we recall the theorem, we discuss its physical meaning, we state the lemmas that we need, and we prove the theorem from the lemmas. The lemmas that belong to Theorem $X$ have the numbers $X.1$, $X.2$, \dots. Nearly all the lemmas are proved in Appendices~\ref{app:tools} to~\ref{app:three}, so readers who are not interested in the technical details can skip them. The remaining appendices contain side results and remarks that are not needed for the proofs of the theorems.

\section{Models and observables}\label{sec:models}
\subsection{Physical units and geometry}

For spins \(\sigma_i=\pm1\), \(0\le i<N\), write \(\boldsymbol{\sigma}=(\sigma_i)_{i=0}^{N-1}\) for a configuration. The Gibbs distribution at fixed disorder is
\begin{equation}\label{eq:gibbs}
 G_{T,H}(\boldsymbol{\sigma})=\frac{1}{Z}\exp\left\{
       \beta\sum_{i<j}J_{ij}\sigma_i\sigma_j+
       h\sum_i z_i\sigma_i\right\},
 \qquad \beta=T^{-1},\quad h=\beta H .
\end{equation}
The coefficients of the field \(z_i\) are independent standard normals, independent of the bonds. The rms field \(H\ge0\) is in energy units and its amplitude in the exponent is \(h=H/T\).
Holding \(h\) fixed on cooling would send \(H\) to zero. A uniform deterministic field is outside the assumptions.

On the Dyson hierarchy~\cite{Dyson,FJP}, \(N=2^n\) and \(d(i,j)\) is the size of the smallest aligned dyadic block containing \(i,j\). On the Kotliar-Anderson-Stein (KAS) ring~\cite{KAS}, \(N\ge2\) is any integer and \(d(i,j)=\min(|i-j|,N-|i-j|)\) in such a way to impose perdiodic boundary conditions. Write \(e=\{i,j\}\) and \(d(e)=d(i,j)\). Throughout, \(1<\rho<2\).
The \(J_e\) are independent centered Gaussians with
\begin{equation}\label{eq:var}
 v_e=\E J_e^2=
 \begin{cases}
  d(e)^{-\rho}-(2N)^{-\rho} & \text{Dyson},\\
  d(e)^{-\rho} & \text{KAS}.
 \end{cases}
\end{equation}
On the hierarchical model each level \(j\le n\) adds variance \((1-2^{-\rho})2^{-j\rho}\) to every pair in a common block of size \(2^j\).
In fact, a pair first joined at scale \(2^j\) receives these increments at \(k=j,\ldots,n\). Summing the geometric progression gives exactly the subtraction in \eqref{eq:var}. The decay exponent of the root-mean-square bond is \(\rho/2\).

For the high-temperature argument we need only a uniform upper bound for a row of variances. Write \(\zeta(\rho)=\sum_{d\ge1}d^{-\rho}\). Then
\begin{equation}\label{eq:row}
 \sum_{j\ne i} v_{\{i,j\}}\le S_\infty,\qquad
 S_\infty=
 \begin{cases}
 [2(2^{\rho-1}-1)]^{-1}&\text{Dyson},\\
 2\zeta(\rho)&\text{KAS}.
 \end{cases}
\end{equation}
This simple formula is shown in Appendix~\ref{app:tools}. Figure~\ref{fig:models} shows the two geometries.
\pic{0.92}{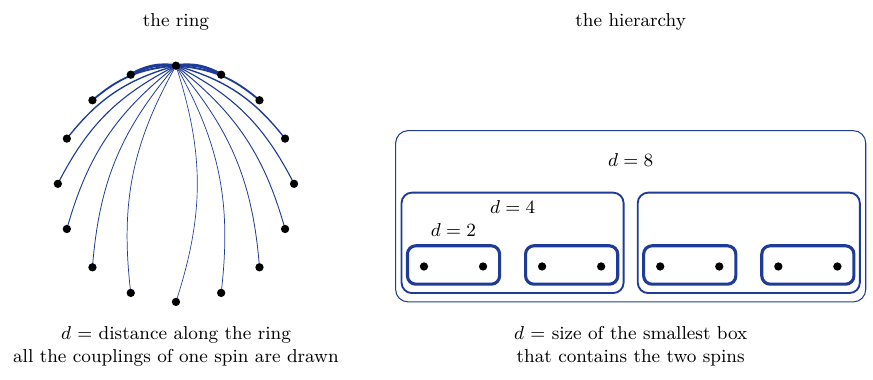}{The two models. Left: the ring, with $N=16$. We have drawn all the couplings of one spin; the line width decreases with distance. Right: the hierarchy, with $N=8$. All pairs of spins are coupled; the variance of the coupling depends only on the smallest box containing the two spins.}{fig:models}

\subsection{Three measurements of fluctuations}
Replicas are independent samples from \eqref{eq:gibbs} with the same disorder. Write \(\av{\cdot}\) for the Gibbs average, \(\E\) for the average over the bonds and site fields, and \(\Es=\E\av{\cdot}\). Define
\begin{align}
 q_{ab}&=N^{-1}\sum_i\sigma_i^a\sigma_i^b,\qquad q=q_{12},\qquad
 q_B=|B|^{-1}\sum_{i\in B}\sigma_i^1\sigma_i^2, \nonumber\\
 \bar{q}_N&=\Es q,\qquad u_N=\Es q^2,\qquad
 V_N=u_N-\bar{q}_N^2,\qquad W_N=\Var_*(q^2).\label{eq:overlaps}
\end{align}
The star denotes the joint law of disorder and replicas. Thus \(\bar{q}_N=N^{-1}\sum_i\E\av{\sigma_i}^2\).
Write \(P_{N,J}\) for the law of \(q\) at fixed disorder: its disorder average is usually denoted by \(P(q)\). A conditioning subscript \(J\) includes the field variables. The variance of \(P_N\) is \(V_N\). To measure fluctuations within one sample, set
\begin{equation}\label{eq:sample}
 S_{N,J}=\av{q^2}-\av{|q|}^2,\qquad
 \mathcal T_N=\E S_{N,J}=\tfrac12\Es Z_4^2,\qquad
 Z_4=\big||q_{12}|-|q_{34}|\big|.
\end{equation}
The last equality follows by conditioning on the disorder and using two independent replica pairs. By total variance,
\(\Var_*(|q|)=\mathcal T_N+\Var_{\rm dis}\av{|q|}\).
At \(H=0\) a global spin reversal changes the sign of \(q\). Even a law supported on one pair \(\{-r,r\}\) can then have large \(V_N\). Both \(W_N\) and \(\mathcal T_N\) vanish for this example.
We say that two models have \emph{common constants} if the same constants can be used in both. In what follows the word \emph{admissible} means that the volume $N$ is allowed in the geometry that we consider: $N=2^n$ in the hierarchy, any $N\ge2$ in the ring.

\section{The results}\label{sec:results}
We use nonconcentration of the overlap as the criterion for replica symmetry breaking. In a field this means $\liminf_N V_N>0$. In zero field we require fluctuations of the magnitude. All large-volume limits are taken through the admissible sizes.

We state here the theorems, with a few comments. The physical meaning is discussed in more detail at the beginning of the section where each theorem is proved.

\subsection{Low temperature: the overlap fluctuates}

This theorem states that the RSB picture of flutuating overlaps hold at low temperature.

\begin{theorem}[Uniform low-temperature bounds]\label{thm:dense}
For each \(1<\rho<2\) and \(0\le H_\text{max}<\infty\), there exist \(a,C,T_0>0\) and \(N_0\) common to the two geometries such that for every \(0<T\le T_0\), \(0\le H\le H_\text{max}\) and \(N\ge N_0\),
\begin{equation}\label{eq:lowdense}
   aT\le W_N\le 1-u_N\le CT,\qquad
   W_N/8\le\mathcal T_N\le CT .
\end{equation}
At the fixed threshold \(\epsilon=a/(16C)\) one has
\begin{equation}\label{eq:gap}
 \frac a8 T\le\Prob_*(Z_4>\epsilon)\le\Prob_*(Z_4\ge\epsilon)
       \le\frac{32C^2}{a}T .
\end{equation}
In addition, \(V_N\ge\Var_*(|q|)\ge W_N/4\).
\end{theorem}
The gap in \eqref{eq:gap} does not depend on $T$. The probability of finding it, averaged over the samples and the four replicas, goes to zero linearly in $T$. This is reasonable: at $T=0$ the ground state is unique apart from the reversal of the spins at $H=0$, so there are no fluctuations of $|q|$, and at small $T$ only a fraction of order $T$ of the samples has two very different configurations with an energy difference of order $T$.

In zero field $\bar{q}_N=0$, because the Gibbs weight does not change when we reverse all the spins. Then \eqref{eq:lowdense} gives $V_N=u_N\ge1-CT$: the signed overlap has a large variance for a trivial reason. At fixed $H>0$ the variance $V_N$ is of order $T$ (Appendix~\ref{app:field}). The following table contains the different cases. Here $\asymp T$ means bounded above and below by positive multiples of $T$, for $N$ large enough.
\begin{center}
\begin{tabular}{@{}lll@{}}
\toprule
Observable & Low-temperature behavior & Field\\
\midrule
Variance of $q_{12}$ & $1-O(T)$ & $H=0$\\
Variance of $q_{12}$ & $\asymp T$ & fixed $H>0$\\
Variance of $q_{12}^2$ & $\asymp T$ & $0\le H\le H_\text{max}$\\
Average thermal variance of $|q_{12}|$ & $\asymp T$ & $0\le H\le H_\text{max}$\\
\bottomrule
\end{tabular}
\end{center}
In the first three rows the variance is computed with the joint law of disorder and replicas. In the last row it is computed at fixed disorder and then averaged.

\subsection{High temperature, strong field, and the edge of the phase}
The second theorem shows the opposite behavior and tells us where the phase with fluctuations can end. It may be regarded as trivial, but someone has to prove it.

Define the upper edge at temperature \(T\) by
\begin{equation}\label{eq:edge}
 H_+(T)=\sup\big(\{0\}\cup\{H>0:\liminf_N V_N(T,H)>0\}\big).
\end{equation}We do not assume that the set of fields with fluctuations is an interval.

\begin{theorem}[Concentration, and the edge of the phase]\label{thm:high}
Let \(K(h)=\E_z\sech^4(hz)\) for a standard normal \(z\). In every volume,
\begin{equation}\label{eq:highdense}
 \beta^2 S_\infty K(\beta H)<1\quad\Longrightarrow\quad
 V_N\le\frac5N\,\frac{K(\beta H)}{1-\beta^2 S_\infty K(\beta H)} .
\end{equation}
In particular \(T>\sqrt{S_\infty}\) suffices for concentration at all fields, since \(0\le K(h)\le1\).

With the definition \eqref{eq:edge}, in both models
\begin{equation}\label{eq:edgedense}
 \lim_{T\downarrow0}H_+(T)=+\infty,\qquad
 H_+(T)\le\frac{4S_\infty}{3\sqrt{2\pi}\,T}\quad(T>0).
\end{equation}
More precisely, there are constants \(A_\rho>1\) and \(K_\rho\ge1\), common to both geometries, such that for \(0<T\le K_\rho^{-1}\)
\begin{equation}\label{single:edge}
 H_+(T)\ge (K_\rho T)^{-1/A_\rho}-1 .
\end{equation}
\end{theorem}
The edge of the phase goes to infinity when the temperature goes to zero. We have a lower and an upper bound, and the powers of $1/T$ are different. The true growth law is not known.

\subsection{An explicit exponent in the mean-field region}
The power $1/A_\rho$ in \eqref{single:edge} is not explicit. For $\rho<4/3$ we have a result with an explicit exponent, and a simpler proof.

\begin{theorem}[An explicit exponent for \(\rho<4/3\)]\label{thm:rate}
If \(1<\rho<4/3\), there exist \(b_\rho,c_\rho>0\) such that at every sufficiently large \(\beta=1/T\) and for every field in the interval
\begin{equation}\label{eq:rate}
 0\le H\le b_\rho\,\beta^{(4-3\rho)/(3\rho-2)}
              (\log\beta)^{-(2-\rho)/(3\rho-2)},
\end{equation}
both geometries satisfy \(\liminf_N V_N\ge c_\rho/[\beta^2(1+H)^2]\).
\end{theorem}

\section{Summary of the proof}\label{sec:summary}

We give here the skeleton of the proof of the central result: at low temperature the overlap fluctuates (Theorem~\ref{thm:dense}). In this summary $C$ and $c$ are constants that may change from line to line.

\begin{enumerate}[leftmargin=*]
\item \emph{Thermal fluctuations against total fluctuations.} The disorder is Gaussian. This implies that the total variance (thermal plus sample to sample) of $|q|$ or of $q^2$ is at most twice the average thermal variance. It is then enough to prove that $W_N=\Var_*(q^2)\ge aT$.

\item \emph{The overlap of a window follows the overlap of the system.} Let $q_B$ be the overlap in a window of $j$ spins. Then
\[
\Es(q_B-q)^2\le C\,T\,j^{-(1-\rho/2)},\qquad 1-\Es q^2\le C\,T .
\]
This is overlap locking. The constant does not depend on the field.

\item \emph{Marks.} This is the main new tools that is introduced in this paper. For a window $B$ of $L=2k$ sites we divide the spins into $k$ pairs of adjacent spins. We say that a pair is \emph{marked} if the product of its two spins is different in the two replicas. A pair is marked with probability of order $T$, because a mark requires that the coupling inside the pair is within distance $T$ of the value where the two signs of the product are degenerate. If there are $m$ marks in the window, then $|q_B|\le1-m/k$.

\item \emph{Marks come in large groups.} This is the main point. A window that contains a mark contains typically more than $k^x$ marks, for any $x<1$. More precisely, the windows with at most $k^x$ marks give to $\Es m$ a contribution that is smaller than the total by a power of $k$.

\item \emph{Conclusion.} From the previous two points
\[
\Es(m/k)^2\ \ge\ c\,T\,k^{x-1}.
\]
If only the difference between $q_B$ and $q$ were fluctuating, we would have $\Es(m/k)^2\le C\,T\,k^{-(1-\rho/2)}+O(T^2)$. For $\rho/2<x<1$ and $k$ large this is a contradiction. The value of $k$ is fixed before the temperature goes to zero. Therefore $q^2$ fluctuates, and $W_N\ge aT$.
\end{enumerate}

The proof of point 4 is by induction on the exponent $x$. We suppose that marks come in small groups. Then:
\begin{itemize}
\item[(a)] By tuning two couplings we find many situations where, with \emph{three} replicas, the first replica is different from the other two in one pair, and the second replica is different from the other two in another pair.
\item[(b)] By integration by parts, the probability of this event can be written as the average of a sum of couplings with signs that depend on the spins.
\item[(c)] This sum can be large only if the spins can choose among many directions in the space of the couplings. The number of directions is controlled by the number of places where the marks are. If the marks are few, the sum is too small, and we have a contradiction.
\end{itemize}
If we know that the marks come in groups larger than $\ell^\theta$ in a tile of $\ell$ pairs, the argument gives groups larger than $k^x$ at the larger scale $k$, for all
\[
x<(2-\rho)+(\rho-1)\,\theta .
\]
We start from $\theta<0$, where nothing has to be proved. The fixed point of the iteration is $x=1$, so that we can arrive as near to $1$ as we want. The improvement at each step becomes small when $\rho\to2$, but for each $\rho<2$ a finite number of steps is enough to pass $\rho/2$.
Figure~\ref{fig:flow} shows how the different results are connected.
\pic{0.95}{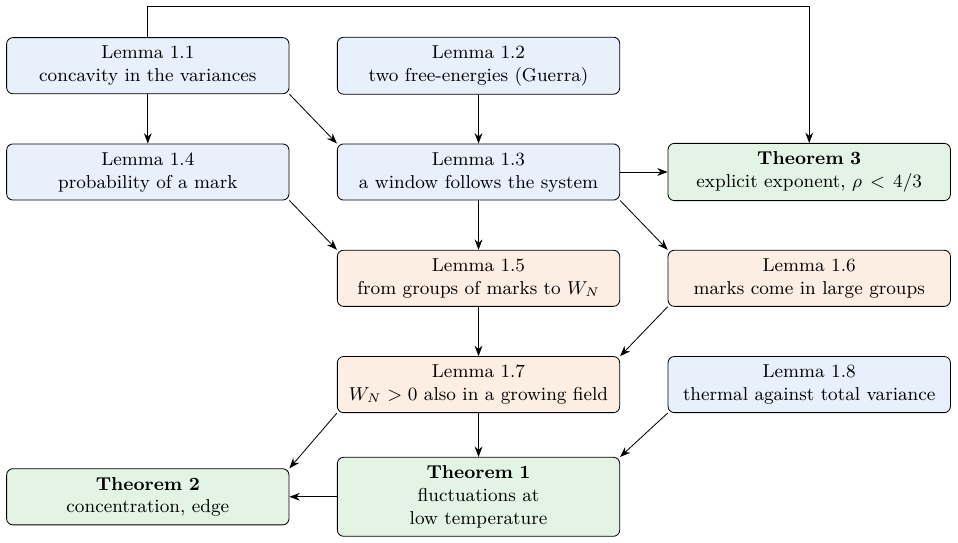}{The logical structure. An arrow means that a result is used in the proof of the next one. Blue: the tools. Orange: the argument on the marks. Green: the theorems. We have not drawn all the arrows: Lemma~\ref{lem:tangent} contains also the inequality of Brascamp and Lieb, which is used nearly everywhere, and Lemma~\ref{lem:thermal} is used also for Theorem~\ref{thm:high}. Theorem~\ref{thm:rate} does not use the marks. It uses only Lemmas~\ref{lem:tangent} and~\ref{sp:lockprop}.}{fig:flow}

\section{The main theorems: schematic explanation of the proofs}\label{sec:schematic}

In this section we explain the ideas, theorem by theorem. The arguments are schematic: we neglect logarithms and constants. The precise statements and the complete proofs are in the following sections.

\subsection{The two tools: windows and marks}

\paragraph{Windows.} The Hamiltonian contains, on each window of size $j$, a small SK model of strength $\lambda=\beta^2j^{1-\rho}$ (as variance per spin). We compare two systems with the same total strength: in the first this piece acts on windows of size $j$, in the second on larger windows. The difference of the free-energies per spin is controlled with the interpolation of Guerra. One finds that the free-energy per spin changes at most by an amount of order $\sqrt{\lambda/j}$. If we move this interaction gradually from the small windows to the large ones, the free-energy per spin changes at a rate equal to $\lambda/4$ times the difference between the squared overlap in the small window and in the large one. Therefore this difference is at most of order $1/\sqrt{\lambda j}=T\,j^{-(1-\rho/2)}$. We sum over the scales $j$, $2j$, $4j$, \dots, up to the volume. There is a delicate point: we need the difference of the overlaps at the physical value of the couplings, and not an average along an interpolation. This is possible because the free-energy per spin is a concave function of the variances of the couplings.

\say{All the windows have the overlap of the whole system, up to $T\,j^{-(1-\rho/2)}$.}
The exponent $1-\rho/2$ is positive exactly for $\rho<2$.
\pic{0.95}{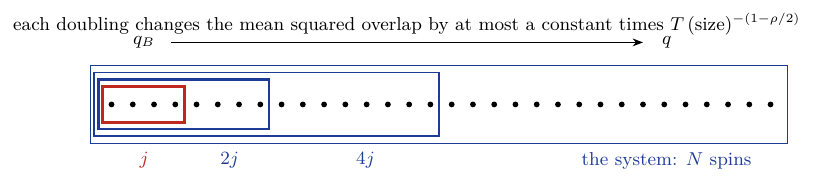}{The overlap $q_B$ of a window of $j$ spins is compared with the overlap $q$ of the system by doubling the window many times. The sum of the errors is dominated by the first step.}{fig:windows}

\paragraph{Marks.} Consider a pair of adjacent spins with a direct coupling $g_i$, in units where its variance is one. All the rest of the system enters only through one number, the threshold $\nu_i$: the value of $g_i$ where the two values of the product of the two spins have the same probability. The probability of a mark is
\[
\tfrac12\sech^2\big(a_i(g_i-\nu_i)\big),\qquad a_i\simeq\beta .
\]
It is of order one only if $|g_i-\nu_i|$ is of order $T$. The threshold does not depend on $g_i$, hence the mark has a probability of order $T$. In a strong field $\nu_i$ may be large, of order $H$, and it is not obvious that $g_i$ arrives there. Here we use again the concavity in the variances: if we make the coupling of the pair stronger, the probability of a mark decreases. It is then enough to compute with a coupling that is as strong as the field, and we find that a mark has a probability at least $c\,T/(1+H)$.
\pic{0.80}{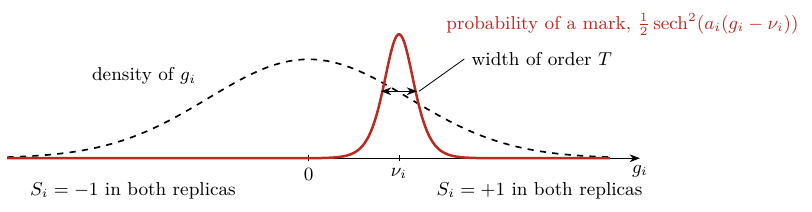}{A pair of spins is a two-level system. Red: the probability of a mark as a function of the coupling $g_i$ of the pair. Dashed: the probability density of $g_i$. Far from the threshold $\nu_i$ the two replicas have the same product $S_i$. The mark needs a coupling at distance of order $T$ from the threshold.}{fig:twolevel}

\subsection{Theorem \ref{thm:dense}: fluctuations at low temperature}
\paragraph{Isolated marks or marks in groups?} In a window of $k$ pairs the average number of marks is of order $Tk$. If the marks were independent, we would have $\Es(m/k)^2\simeq T/k$. This is smaller than what is allowed by the locking of the windows, that is, $T\,k^{-(1-\rho/2)}$: no contradiction, one state would be possible. If a window with marks contains typically $k^x$ marks, then
\[
 \Es(m/k)^2\ \simeq\ T\,k^{x-1},
\]
and for $x>\rho/2$ this is more than what is allowed. The overlap of the window moves too much, unless the overlap of the whole system moves with it (Figure~\ref{fig:crowds}). So we must prove that marks come in groups.
\say{A mark is never almost alone.}
\pic{0.85}{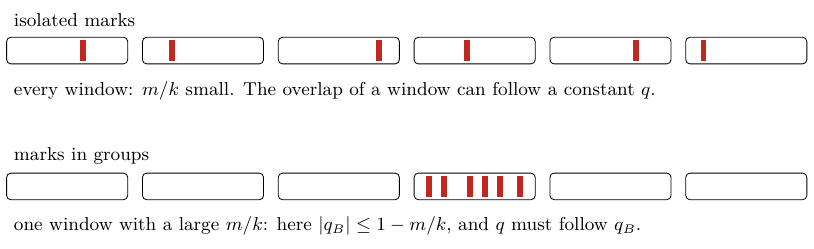}{The same number of marks in many windows. Above: the marks are isolated, and the overlap of each window can remain near a constant. Below: the marks come in a group. The overlap of one window changes by a finite amount, and the overlap of the system must change with it.}{fig:crowds}

The proof must give an estimate that does not depend on the field. Let us describe one step of the induction, from the scale $\ell$ to the scale $k$.

\paragraph{Lower bound.} Suppose that a finite fraction of the marks is in windows with at most $k^x$ marks. When the coupling of a pair crosses its threshold, only few other pairs change. We take two such pairs $i$ and $j$. We can change the two couplings $g_i$ and $g_j$ almost independently, and we have four sectors, given by the signs of the two products. By tuning the two couplings we can put three of these sectors at the same free-energy. We need the tie of three sectors, and not of four, because we have only two parameters. In this situation three replicas are in the three sectors with a finite probability. The first replica is the odd one in one pair, and the second replica is the odd one in the other pair. The tuning costs a factor $T$ for each coupling. Let $n_1$ and $n_2$ be the numbers of pairs where the odd replica is the first or the second. The number of pairs $(i,j)$ is $k^2$, and we find that $\Es[n_1n_2]$, restricted to windows with few marks, is of order $(kT)^2$, apart from small powers of $k$.

\pic{0.85}{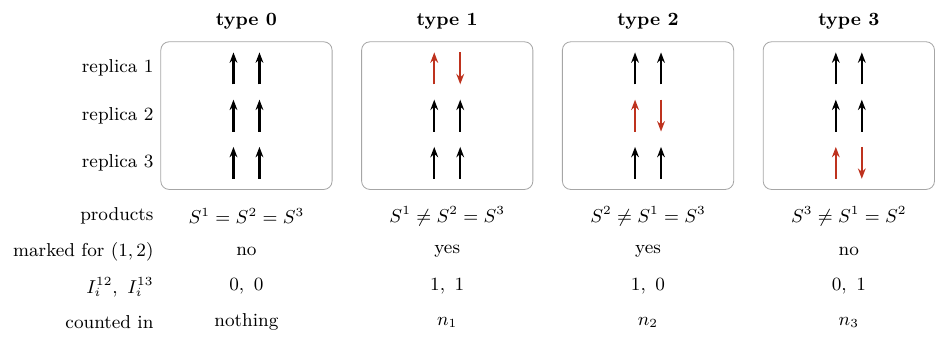}{Three replicas on one pair of spins. If the products of the two spins are not all equal, one replica is the odd one. The numbers $n_1$, $n_2$, $n_3$ count the pairs of the three types in a window. The number of marks between the replicas 1 and 2 is $m=n_1+n_2$.}{fig:types}
\pic{0.75}{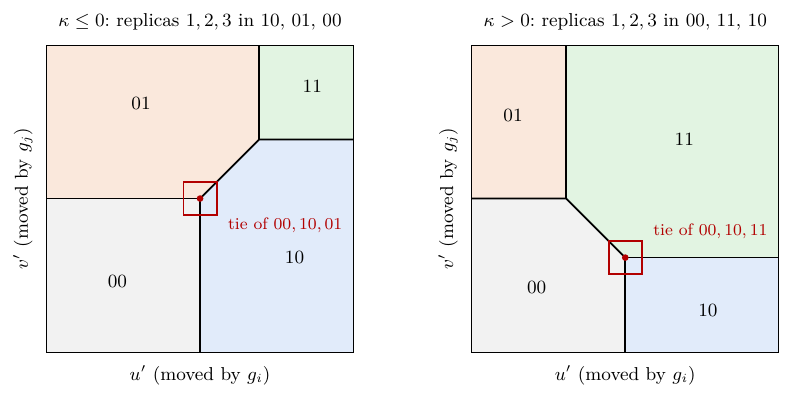}{Two couplings are two knobs. The four sectors $00$, $10$, $01$, $11$ are the four values of the two products. In each region of the plane one sector dominates. With two knobs we can reach a point where three sectors have the same weight. In a square of side of order $T$ around this point the three replicas are in three different sectors with a finite probability. The quantity $\kappa$ measures the interaction of the two pairs: its sign decides which three sectors meet.}{fig:tuning}
\say{If a mark were often almost alone, then $\Es[n_1n_2]\ge{\rm const}\,(Tk)^2$.}

\paragraph{Upper bound.} For two pairs $i$ and $j$, the event that the odd replicas are different can be measured with the four couplings that connect the two pairs. An integration by parts gives
\[
2\,\Es[n_1n_2]\ \simeq\ \Es\big[\,G\cdot V(\boldsymbol{\sigma}^1,\boldsymbol{\sigma}^2)\,\big],
\]
where $G$ is the vector of the couplings in the window and $V$ is a vector that depends on the spins of the two replicas. If $V$ were fixed, $G\cdot V$ would have zero average. The spins choose $V$, and they can choose it in order to make $G\cdot V$ large. How large? The best choice among $\mathcal N$ directions gives $|V|\sqrt{2\log\mathcal N}$. We divide the window in $J=k/\ell$ tiles of $\ell$ pairs. By the induction hypothesis the tiles with less than $\ell^\theta$ marks can be neglected. If there are at most $k^z$ marks, with $z$ slightly larger than $x$, they are in at most $M\simeq k^z/\ell^\theta$ tiles. The number of ways of choosing the tiles is at most $(J+1)^M$, hence $\log\mathcal N\simeq M\log J$.

The spins inside the chosen tiles are still free, and we cannot simply count them. This is the most delicate point of the proof. We compare the Gibbs probability of a configuration with given couplings and with couplings shifted in a direction that depends on the configuration. The sum of the probabilities is always one, before and after the shift. This gives an exponential bound where the configurations inside the tiles cost only a term proportional to $M$, and not to the number of configurations.

\paragraph{The contradiction.} We choose $\ell\simeq k^{\rho-1}$, so that $J\simeq k^{2-\rho}$. The upper bound is smaller than the lower bound if $M\ll J$, up to logarithms, that is, if
\[
z-(\rho-1)\theta<2-\rho .
\]
This is the condition written in the summary (Figure~\ref{fig:ladder}). In the actual proof all the losses are small powers of $k$, and we arrive at
\[
\Es[m\,\ind_{\{m\le k^x\}}]<T\,k^{1-p}
\]
with some $p>0$ that does not depend on the field.
The new point with respect to a simple counting is the use of the tiles (Figure~\ref{fig:marks}). If we count the possible positions of $k^x$ marks among $k$ pairs, the logarithm of their number is $k^x\log k$, and we need $k^x\ll k^{2-\rho}$. As we need also $x>\rho/2$, this works only for $\rho<4/3$.
\say{Do not count the marks. Count the tiles.}
A tile with few marks can be neglected, by the induction. A tile with many marks is one object.
\pic{0.92}{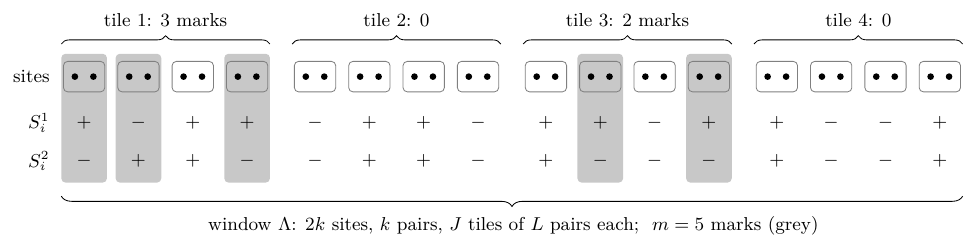}{A window of $k=16$ pairs, divided in $J=4$ tiles of $\ell=4$ pairs. $S_i^1$ and $S_i^2$ are the products of the two spins of the pair $i$ in the two replicas. The pair is marked if they are different. Here $m=5$, and the marks are in only two tiles.}{fig:marks}
\pic{0.55}{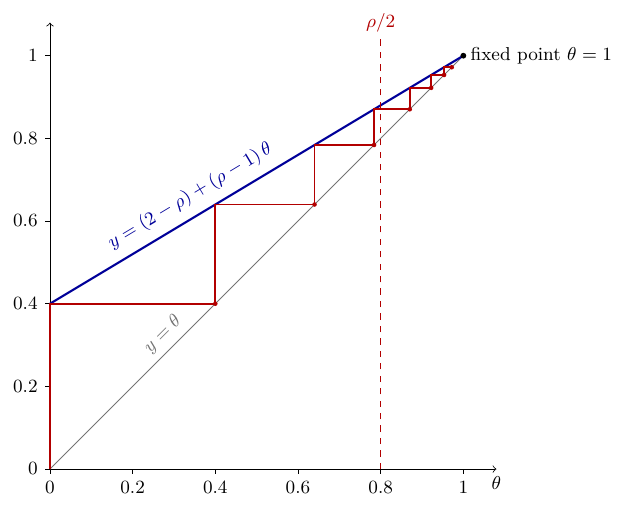}{The iteration of the exponent, for $\rho=1.6$. If we know that a tile with marks has more than $\ell^\theta$ marks, one step gives any exponent below the blue line. The iteration goes to the fixed point $\theta=1$ for all $\rho<2$, and after a finite number of steps it passes the value $\rho/2$ that we need. In the proof the steps are a little smaller than those of the figure, because the inequality must be strict.}{fig:ladder}

\paragraph{The field.} The probability of a mark is smaller by a factor $1+H$ in a field, while the windows with few marks lose a factor $k^{-p}$. We compensate the first factor by taking a larger window, $k\simeq(1+H)^{m_\rho}$. The argument needs $\beta\ge k^4$ (in suitable units). Therefore it works for $T\le{\rm const}\,(1+H)^{-4m_\rho}$. This is the origin of the power $A_\rho=4m_\rho$ in the edge of the phase, Theorem~\ref{thm:high}. If the field is bounded, $H\le H_\text{max}$, we obtain $W_N\ge aT$, with constants that depend only on $H_\text{max}$.

\paragraph{From the total to the thermal variance.} We fix the first replica $\boldsymbol{\sigma}^1=s$. Conditionally on $s$ the law of the disorder is a Gaussian multiplied by $e^{g\cdot X(s)}/Z(g)$. The logarithm of $Z$ is convex, so this law is more concentrated than the original Gaussian. The inequality of Brascamp and Lieb bounds the variance of any function by the average of its squared gradient, measured with the inverse of the second derivative of the potential. The gradient of a thermal average is a thermal covariance, and the result is that the fluctuations with the disorder are not larger than the thermal ones. A gauge transformation shows that the average does not depend on $s$. The final result is $\Var_*F\le2\,\E\Var_{\rm th}F$, for $F=|q|$ or $F=q^2$.

\paragraph{From the variance to the gap.} We know that the average of $(|q_{12}|-|q_{34}|)^2$ is of order $T$. It could come from many small differences. But $1-\Es q^2$ is also of order $T$, and a difference smaller than $\epsilon$ contributes at most $\epsilon\,(1-q_{12}^2+1-q_{34}^2)$, whose average is $O(\epsilon T)$. If $\epsilon$ is small, but independent of $T$, this contribution is negligible. The variance comes from differences larger than $\epsilon$, which appear with probability of order $T$.

\subsection{Theorem \ref{thm:high}: concentration, and the edge of the phase}

The variance of the overlap is bounded by $5\chi_N/N$, where $\chi_N$ is the spin glass susceptibility
\[
\chi_N=\frac1N\,\E\sum_{ij}\big(\av{\sigma_i\sigma_j}-\av{\sigma_i}\av{\sigma_j}\big)^2 .
\]
We must prove that $\chi_N$ is bounded. We pin the spin $i$. The correlation of the spins $i$ and $j$ is the response of $\av{\sigma_j}$ to this pinning, multiplied by $1-\av{\sigma_i}^2$. This last factor is small in a strong field, and it gives $K(h)=\E\sech^4(hz)$. The response is odd in the couplings of the spin $i$, so its average is zero, and its variance is bounded by the squared derivatives with respect to these couplings. The derivatives are correlations in a system with one spin less. In this way we find a recursion that is convergent if $\beta^2S_\infty K(\beta H)<1$, where $S_\infty$ is the sum of the variances of the couplings of one spin. For large $h$ we have $K(h)\simeq{\rm const}/h$, and this gives the bound $H\le{\rm const}/T$ on the edge. The lower bound on the edge is the growing field of the previous subsection.
\pic{0.52}{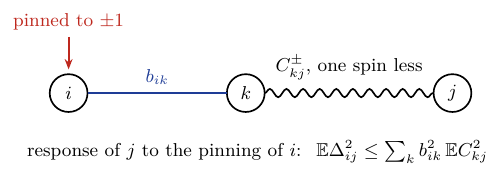}{The recursion for the susceptibility. We pin the spin $i$ and we look at the response of the spin $j$. The derivative of the response with respect to the coupling $b_{ik}$ is a correlation between $k$ and $j$ in a system with one spin less.}{fig:pin}

\subsection{Theorem \ref{thm:rate}: an explicit exponent for \texorpdfstring{$\rho<4/3$}{rho below 4/3}}

Here we use a simpler argument with three replicas, without induction. Let $t=(1-\Es q)/2$ be the average fraction of the sites where two replicas are different. One proves that $t$ is at least of order $T/(1+H)$. Suppose that the overlap does not fluctuate. Then in a window of $L$ sites each pair of replicas differs in about $tL$ sites, and with three replicas the first is the odd one in about $tL/2$ sites and the second in about $tL/2$ sites. As before, this can be measured with the couplings in the window, which are at least of size $w\simeq\beta L^{-\rho/2}$. Integration by parts gives an energy of order $w\,(tL)^2$. On the other hand there are about $\exp\{tL\log(1/t)\}$ ways to choose the sites that are different, and the maximum of so many Gaussian variables of standard deviation of order $tL$ is of order $(tL)^{3/2}\sqrt{\log(1/t)}$. We have a contradiction if
\[
w^2\,tL\gg\log(1/t),\qquad\mbox{that is,}\qquad \beta\,L^{1-\rho}\gg(1+H)\log\beta .
\]
At the same time $L$ must be so large that the overlap of the window follows the overlap of the system: $T\,L^{-(1-\rho/2)}\ll t^2$, that is, $L^{1-\rho/2}\gg\beta(1+H)^2$. The two conditions are compatible at bounded field if $\rho-1<1-\rho/2$, that is, $\rho<4/3$. This is the same value where the critical behavior changes from mean-field to non-mean-field. If we keep the dependence on $H$, we obtain the exponent of the theorem.
\say{In this argument the value $4/3$ is a limit of the proof, not of the phase.}
\pic{0.80}{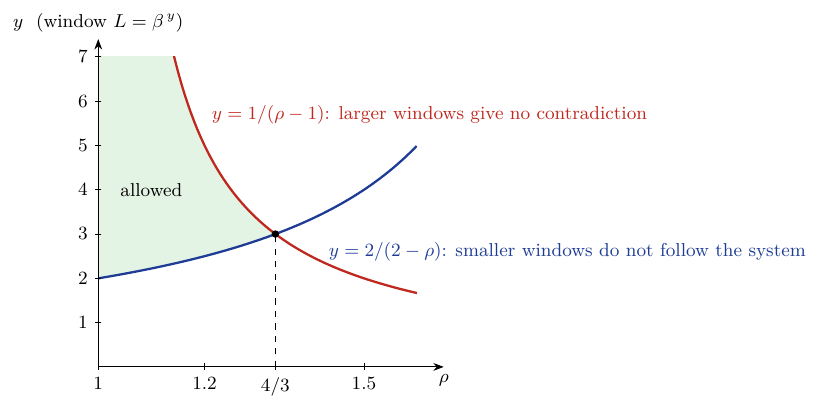}{The size of the window in the proof of Theorem~\ref{thm:rate}, at bounded field and without logarithms. We write $L=\beta^y$. The window must be large enough to follow the system (above the blue line) and small enough to give a contradiction (below the red line). The two lines meet at $\rho=4/3$.}{fig:exponents}

\section{Proof of Theorem \ref{thm:dense}: fluctuations at low temperature}\label{sec:proofone}

\subsection{The theorem}
\begin{recall}{Theorem~\ref{thm:dense} (uniform low-temperature bounds).}
For each \(1<\rho<2\) and \(0\le H_\text{max}<\infty\), there exist \(a,C,T_0>0\) and \(N_0\) common to the two geometries such that for every \(0<T\le T_0\), \(0\le H\le H_\text{max}\) and \(N\ge N_0\),
\begin{equation*}\tag{\ref{eq:lowdense}}
   aT\le W_N\le 1-u_N\le CT,\qquad
   W_N/8\le\mathcal T_N\le CT .
\end{equation*}
At the fixed threshold \(\epsilon=a/(16C)\) one has
\begin{equation*}\tag{\ref{eq:gap}}
 \frac a8 T\le\Prob_*(Z_4>\epsilon)\le\Prob_*(Z_4\ge\epsilon)
       \le\frac{32C^2}{a}T .
\end{equation*}
In addition, \(V_N\ge\Var_*(|q|)\ge W_N/4\).
\end{recall}

\subsection{What it means}
Let us consider the experiment with four replicas. We take one sample, with its couplings and its random fields. We extract four equilibrium configurations, and we measure $|q_{12}|$ and $|q_{34}|$. If there is only one state (and at zero field the reversed one), the two results are equal when the volume is large. The theorem says that this is false.
\say{Two measurements of $|q|$ in the same sample differ by a finite amount with probability of order $T$.}

\begin{itemize}
\item \emph{The volume.} The probability does not go to zero when the volume goes to infinity. This is the crucial point. In the droplet picture \cite{FisherHuse} one can also find two configurations that differ by a finite fraction of the spins, but the probability goes to zero as a power of the size of the system.
\item \emph{The temperature.} The probability is of order $T$, because we need two configurations whose energies differ by an amount of order $T$. The temperature enters in the probability, and not in the difference of the overlaps: the threshold $\epsilon=a/(16C)$ does not depend on $T$. So at low temperature the overlap is almost always near to one, but with a small probability it is far from its typical value (Figure~\ref{fig:pq}).
\item \emph{The order of the limits.} The threshold $N_0$ does not depend on $T$. The bounds are therefore valid in the thermodynamic limit at fixed $T$, and also at a fixed large volume when the temperature goes to zero.
\item \emph{The three variances.} $V_N$ is the variance of the overlap with its sign. At zero field it is large only because of the global reversal. $W_N$ is the variance of $q^2$: the reversal is not present, but $q^2$ could be fixed in each sample and change from sample to sample. $\mathcal T_N$ is the average of the \emph{thermal} variance of $|q|$. It is this last quantity that tells us that replica symmetry is broken in the usual sense: there are fluctuations at fixed disorder.
\item \emph{The field.} Nothing changes if we put a random field, however large, if the temperature is low enough. At $H>0$ there is no symmetry that can be blamed for the fluctuations.
\item \emph{The value of $\rho$.} The theorem holds on both sides of $\rho=4/3$. The constants depend on $\rho$, and we have no control of them when $\rho\to2$.
\end{itemize}
This behavior is that suggested by mean-field theory, where at low temperature $P(q)$ has a peak near $q=1$ and a continuous part with a weight proportional to $T$. We stress again that we do not prove this form of $P(q)$.
\pic{0.88}{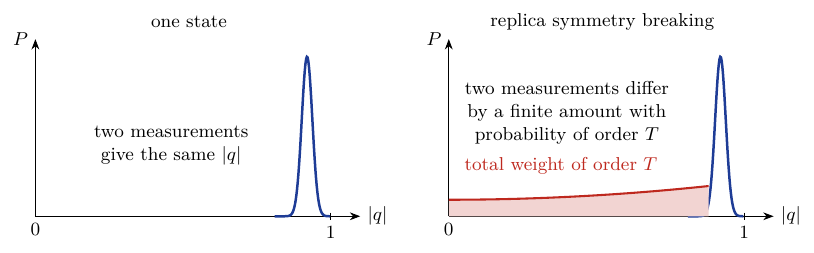}{A sketch of the distribution of $|q|$ at low temperature. Left: one state. Right: replica symmetry breaking, as suggested by mean-field theory. Theorem~\ref{thm:dense} proves that two measurements differ by a finite amount with probability of order $T$. It does not prove the form of the curve.}{fig:pq}

\subsection{First step: concavity in the variances}
The free-energy \(\E\log Z\) is a function of the variances of the couplings and of the fields. The first lemma \cite{pei} says that this function is concave.

\lemmasof{1}
\begin{lemma}[Concavity in the variances]\label{lem:tangent}
Write \(\widehat{\mathcal F}(v)\) for the expected log partition function of \(\sum_i\sqrt{v_i}\,g_iX_i(\boldsymbol{\sigma})\), where the \(X_i\) are spin products and the \(g_i\) are independent standard normals. Then \(\widehat{\mathcal F}\) is concave on every segment, and for \(v,v'\ge0\)
\begin{equation}\label{sp:tangent}
 \widehat{\mathcal F}(v')-\widehat{\mathcal F}(v)
 \le\frac12\sum_i(v_i'-v_i)(1-\E\av{X_i}_0^2),
\end{equation}
where \(\av{\cdot}_0\) is the Gibbs average at the variances \(v\).
\end{lemma}

\emph{In words.} If we know the difference of two free-energies, we know something on the correlations at \emph{one} of the two points, and not only on the average along the path from one point to the other. We use this property three times: to compare a window with the system, to estimate the probability of a mark, and in the proof of Theorem~\ref{thm:rate}. The proof is in Appendix~\ref{app:tools}.

\subsection{Second step: a window follows the system}\label{sec:spatial}
We need some notation. 
Let \(\mathcal W_j\) be the family of windows of length \(j\).
Use every origin on the ring, even at \(j=N\), and each distinct
aligned block once on the hierarchy. Put \(b_j=|\mathcal W_j|\).
Every site belongs to \(d_j=b_j\,j/N\) windows, so the two respective
multiplicities are \(j\) and \(1\).
Write \(\tau_i=\sigma_i^1\sigma_i^2\) and \(Q_j=b_j^{-1}\sum_{B\in\mathcal W_j}q_B^2\). 
Take a base exponent \(G\) made of independent centered Gaussian site
and pair terms, allowing zero variances. We assume invariance of their
variances under translations on the ring or tree automorphisms on the
hierarchy. In particular any window can be sent to any other by a
symmetry preserving the labels within windows. For each window use
a fresh set of independent standard Gaussians, independent also of \(G\),
and set
\[
 \spX_j(\boldsymbol{\sigma})=\frac{1}{\sqrt{d_j}}\sum_{B\in\mathcal W_j}
 \left(\frac{g_{B,0}}{\sqrt2}
 +\frac1{\sqrt j}\sum_{\substack{i<k\\ i,k\in B}}g_{B,ik}\sigma_i\sigma_k\right).
\]
The covariance contributed by \(B\) is
\((\sum_{i\in B}\tau_i)^2/(2d_j\,j)\), including the scalar term.
Thus the total covariance is \(NQ_j/2\). For the global interaction
we take one window consisting of all sites, which gives the same
covariance as repeating this window over all ring origins. With
\(\mathcal F(Y)=N^{-1}\E\log\sum_{\boldsymbol{\sigma}} e^{Y(\boldsymbol{\sigma})}\), fix \(\lambda>0\)
and write \(\mathcal F_j=\mathcal F(G+\sqrt\lambda\,\spX_j)\).

\begin{lemma}[Window comparison]\label{sp:comparison}
For every allowed length \(L\),
\begin{equation}\label{sp:window}
 0\le \mathcal F_N-\mathcal F_L\le
 \lambda\min\left\{\frac14,\frac{4096}{\sqrt{\lambda L}}\right\}.
\end{equation}
\end{lemma}

\emph{In words.} The term $\spX_j$ is an SK interaction of strength one inside each window of size $j$. If we move an interaction of strength $\lambda$ from the windows of size $L$ to the whole system, the change of the free-energy per spin is not of order $\lambda$, but at most of order $\sqrt{\lambda/L}$. This is the same type of estimate that one finds for the finite-size corrections of the SK model. The proof uses an interpolation of Guerra type~\cite{Guerra} on a finite grid. The crucial step is to average the fluctuations on each side of an occupied interpolation node, following the method of Aronow and Lopatto~\cite{AL}. The proof is long, and it is in Appendix~\ref{app:window}.

\begin{lemma}[Spatial estimate]\label{sp:lockprop}
For \(1<\rho<2\), every \(T>0\), every \(H\ge0\), and every interval
of \(j\) sites on the ring or aligned dyadic block of \(j\) sites in
the hierarchy,
\begin{equation}\label{sp:locking}
 \Es[(q_B-q)^2]\le C_\rho T j^{-(1-\rho/2)},
 \qquad 1-u_N\le C_\rho T .
\end{equation}
The constant is independent of the volume, the window and the field.
\end{lemma}

\emph{In words.} This is overlap locking. The factor $T$ is essential: the events that give a lower bound on the variance of the overlap have a probability of this same order. The estimate does not depend on the field. The idea of the window construction is that of \cite{locking}. The interaction between the spins of a window contains an SK model of strength $\lambda\simeq\beta^2j^{1-\rho}$; Lemma~\ref{sp:comparison} and Lemma~\ref{lem:tangent} give an error $1/\sqrt{\lambda j}$ for each doubling of the window, and we sum over the doublings. The proof is in Appendix~\ref{app:window}.

\subsection{Third step: marked pairs}\label{sec:units}

A window can track the global overlap perfectly even when both are almost deterministic. To obtain a lower bound, we count changes in the relative orientation of neighboring spins~\cite{absdraft}. Two estimates are needed. The first says how often a given pair changes. The second says how many other pairs change with it.

Take \(k=2^j\) and a block \(B\) of \(L=2k\) sites, starting at \(2r\) with \(k\mid r\) and \(2(r+k)\le N\). Use pairs
\[
  (l_i,r_i)=(2(r+i),2(r+i)+1),\qquad 0\le i<k .
\]
These are siblings in the hierarchy and nearest neighbors on the ring. The ring need not have dyadic size. With \(S_i(\boldsymbol{\sigma})=\sigma_{l_i}\sigma_{r_i}\), put
\[
\begin{gathered}
 S_i^a=S_i(\boldsymbol{\sigma}^a),\qquad I_i^{ab}=\ind_{\{S_i^a\ne S_i^b\}},\qquad I_i=I_i^{12},\\
 m_{ab}=\sum_{i=0}^{k-1}I_i^{ab},\qquad m=m_{12}.
\end{gathered}
\]
A pair with \(I_i=1\) is called marked. Its two site overlaps are opposite, and its contribution to \(q_B\) vanishes. In particular, \(|q_B|\le 1-m/k=1-2m/L\).

For geometry \(\mathcal G\) use \(b=\beta/\sqrt{c_{\mathcal G}}\), and keep the field coefficient \(h=\beta H\). Explicitly,
\[
 c_{\mathrm{ring}}=(2\zeta(\rho)+2-2^{-\rho})^{-1},\qquad
 c_{\mathrm{tree}}=\frac{2^{\rho-1}-1}{1-2^{-\rho}} .
\]
Let \(u_{\min},u_0\) be the smaller and larger of the two values of \(\sqrt{c_{\mathcal G}}\). Then \(F_*=u_0H\) gives \(|h|\le bF_*\). By \eqref{eq:row}, \(c_{\mathcal G}S_\infty\le1\) in each model, so the sum of squared bond coefficients incident to a site in the Gibbs exponent is at most \(b^2\).

Write \(a_eG_e\) for the coefficient multiplying the spin product on bond \(e\) in the exponent, with \(G_e\) standard normal and \(a_e=\beta\sqrt{v_e}\). For a direct pair bond use \(a_i,g_i\) for its amplitude and Gaussian. Set \(g_i=0\) temporarily, and denote the partition sums over \(S_i=\pm1\) by \(Z_\pm\). Reinstating \(g_i\) multiplies them by \(e^{\pm a_i g_i}\). It follows that the threshold and the mark probability are
\begin{equation}\label{de:mark}
 \nu_i=\frac{1}{2a_i}\log\frac{Z_-}{Z_+},\qquad
 \av{I_i}=\frac12\sech^2\bigl(a_i(g_i-\nu_i)\bigr).
\end{equation}
This probability is appreciable only near the random threshold \(\nu_i\). The threshold is independent of \(g_i\), even in a field.

\begin{lemma}[One marked pair]\label{single:activation}
Suppose \(H\ge0\), \(b\ge1\). With \(\phi\) the standard normal density, put
\begin{equation}\label{single:activity}
 c_*=\frac{\phi(4)}{(2\exp(1))^2},\qquad
 c_H=\frac{c_*}{1+u_0H}.
\end{equation}
Then \(\Es I_i\ge c_H/b\) for every direct pair, and \(\Es m\ge c_H k/b\).
\end{lemma}

\emph{In words.} In each pair there is a mark with probability at least of order $T$ (we recall that $1/b$ is proportional to $T$). The field can reduce this probability only by a factor of order $1+H$. The proof is in Appendix~\ref{app:mark}.

\subsection{Fourth step: marks come in large groups}
Put \(\sigma=\rho/2\). The spatial comparison \eqref{sp:locking}, with the two fixed unit conversions absorbed into a common \(S>0\), gives
\begin{equation}\label{de:spatial}
 1-u_N\le S/b,\qquad \Es[(q_B-q)^2]\le S k^{\sigma-1}/b .
\end{equation}
Since \(m/k\le1-|q_B|\le1-q^2+|q_B-q|\), we have
\begin{equation}\label{de:target}
 \Es[(m/k)^2]\le 2W_N+2(1-u_N)^2+2\Es[(q_B-q)^2]
       \le 2W_N+2S^2/b^2+2S k^{\sigma-1}/b .
\end{equation}

\begin{lemma}[From groups of marks to a variance bound]\label{single:scale}
Let \(k\) be dyadic, \(N\ge2k\), \(k\ge S\) and \(b\ge k^4\).
Suppose there are \(p>0\) and \(\sigma<x<1\) such that
\begin{equation}\label{single:scaleass}
 \Es[m\ind_{\{m\le k^x\}}]<\frac{k^{1-p}}b,\qquad
 k^p\ge\frac{2}{c_H},\qquad k^{x-\sigma}\ge\frac{16S}{c_H},
\end{equation}
where the first inequality holds for every aligned block of \(k\) pairs.
Then \(W_N\ge 2S/(bk)\).
\end{lemma}

\emph{In words.} The lemma transforms the information on the marks into a lower bound on the fluctuations. If the windows with less than $k^x$ marks are negligible, the marks are concentrated in few windows, where the overlap must be far from one. The windows follow the system, and so $q^2$ fluctuates. The proof is short, and we give it below.

The next lemma says that the hypothesis is always true. It is the heart of the paper.

\begin{lemma}[Marks come in large groups]\label{lem:groups}
For every \(x<1\) there are \(p>0\) and \(k_0\) such that, for all dyadic \(k\ge k_0\), both models, every aligned block of \(k\) pairs, every \(b\ge k^4\) and every field coefficient \(h\in\mathbb R\),
\begin{equation}\label{single:power}
 \Es[m\ind_{\{m\le k^x\}}]< b^{-1}k^{1-p}.
\end{equation}
\end{lemma}

Here \(m\) counts the marks between replicas 1 and 2. In particular the estimate is uniform in the volume containing the block. The weight \(m\) gives the contribution of the event to the expected number of marks. No bound on the probability of \(m=0\) is required.

\emph{In words.} The average number of marks is of order $k/b$. The windows with less than $k^x$ marks give a contribution that is smaller by a factor $k^{-p}$. If we sit on a mark and we look around, we see more than $k^x$ other marks, with a probability that goes to one when $k$ goes to infinity. The proof is the induction that we have described in Section~\ref{sec:schematic}, and it is in Appendix~\ref{app:groups}.

\begin{lemma}[Fluctuations in a growing field]\label{thm:growing}
For each \(1<\rho<2\) there are \(A_\rho>1\), \(m_\rho\ge1\), \(c_\rho>0\) and \(K_\rho\ge1\), with \(A_\rho=4m_\rho\), common to both geometries, such that for \(H\ge0\)
\begin{equation}\label{de:power}
 \begin{aligned}
 &0<T\le K_\rho^{-1}(1+H)^{-A_\rho},\qquad
 N\ge K_\rho(1+H)^{A_\rho/4}\\
 &\hspace{12mm}\Longrightarrow\quad
 W_N\ge c_\rho T(1+H)^{-m_\rho}.
 \end{aligned}
\end{equation}
At fixed \(0<T\le K_\rho^{-1}\), in either model,
\begin{equation}\label{single:field}
 \liminf_N W_N(T,H)>0
 \quad\text{for all }0\le H\le (K_\rho T)^{-1/A_\rho}-1 .
\end{equation}
\end{lemma}

\emph{In words.} This is the conclusion of the argument on the marks. It is stronger than what we need for Theorem~\ref{thm:dense}, because the field may grow when the temperature decreases. The reason is that in Lemma~\ref{lem:groups} the exponent \(p\) does not depend on the field: we can increase the size of the block to offset the loss of a factor of order \(1+H\) in Lemma~\ref{single:activation}. We shall use this fact in the proof of Theorem~\ref{thm:high}. The constants \(A_\rho\) and \(K_\rho\) are the same as in \eqref{single:edge}. The proof is given below.

\subsection{Fifth step: thermal variance against total variance}
Up to now we have controlled the total variance of $q^2$. The last lemma tells us that the thermal fluctuations are at least one half of the total.

\begin{lemma}[Thermal variance against total variance]\label{lem:thermal}
Let \(S,U\) be two independent equilibrium configurations at fixed disorder. Suppose \(|F(s,t)|\le1\) and \(F(\epsilon s,\epsilon t)=F(s,t)\) for every sitewise sign vector \(\epsilon\). Then
\begin{equation}\label{eq:BLpair}
 \Var_* F(S,U)\le 2\E\Var_{\rm th} F(S,U),
\end{equation}
where the thermal variance on the right is over both configurations.
\end{lemma}

Both \(|q|\) and \(q^2\) satisfy these conditions, since each factor \(s_i t_i\) is invariant.

\emph{In words.} \textbf{What fluctuates from sample to sample must fluctuate also inside a sample.}
The Gaussian law of the couplings and of the field is essential here. The proof is in Appendix~\ref{app:thermal}.

\subsection{The proofs}
We now prove Lemmas~\ref{single:scale} and~\ref{thm:growing}, and then the theorem.

\beginproof{Lemma~\ref{single:scale}}
Set \(A=16S/c_H\) and \(D=Ak^\sigma\). The two numerical conditions in
\eqref{single:scaleass} give \(k^{-p}\le c_H/2\) and \(D\le k^x\).
Since \(2k\le N\), the block starting at \(r=0\) is admissible.
In this block, monotonicity in the cutoff gives
\[
 \Es[m\ind_{\{m\le D\}}]\le \Es[m\ind_{\{m\le k^x\}}]
 < k^{-p}k/b\le c_Hk/(2b).
\]
Subtracting from the lower bound in Lemma~\ref{single:activation}
leaves at least \(c_Hk/(2b)\) marks in expectation on \(\{m>D\}\).
It follows that
\[
 \Es[(m/k)^2]\ge\frac{D}{k^2}\Es[m\ind_{\{m>D\}}]
 \ge \frac{8S}{b}k^{\sigma-1}.
\]
In \eqref{de:target}, the two error terms together are at most
\(4S k^{\sigma-1}/b\), since \(Sk\le k^2\le k^4\le b\) and
\(k^{-1}\le k^{\sigma-1}\). Subtracting them gives
\(2W_N\ge 4S k^{\sigma-1}/b\), hence \(W_N\ge 2S/(bk)\).
\finishproof{Lemma~\ref{single:scale}}

\beginproof{Lemma~\ref{thm:growing}}
Fix \(\sigma=\rho/2<x<1\). Take \(p>0\) and a dyadic threshold \(k_0\ge1\) from Lemma~\ref{lem:groups}. Use the common constant \(S\) of \eqref{de:spatial}. Set
\[
 \begin{aligned}
 m_\rho&=\max\{1,1/p,1/(x-\sigma)\},\\
 B_0&=\max\{k_0,S,2(1+u_0)/c_*,16S(1+u_0)/c_*\},\qquad C_0=2B_0^{m_\rho}.
 \end{aligned}
\]
Given \(H\ge0\), choose a dyadic \(k\) between \([B_0(1+H)]^{m_\rho}\) and twice this quantity. Then \(k\ge\max\{k_0,S\}\), \(k\le C_0(1+H)^{m_\rho}\), and
\[
 k^p\ge 2/c_H,\qquad k^{x-\sigma}\ge16S/c_H,
\]
because both powers are at least \(B_0(1+H)\) and \(1+u_0H\le(1+u_0)(1+H)\).

For \(N\ge2k\) and \(b\ge k^4\), the estimate \eqref{single:power} and our choice of \(k\) give all the hypotheses of Lemma~\ref{single:scale}. Thus
\[
  W_N\ge\frac{2S}{bk}\ge\frac{2Su_{\min}}{C_0}\,T(1+H)^{-m_\rho}.
\]
Here \(1/b=\sqrt{c_{\mathcal G}}\,T\). Choose
\[
 A_\rho=4m_\rho,\qquad K_\rho=\max\{1,u_0 C_0^4,2C_0\},\qquad
 c_\rho=2Su_{\min}/C_0 .
\]
The two hypotheses in \eqref{de:power} now imply \(b\ge K_\rho(1+H)^{4m_\rho}/u_0\ge k^4\) and \(N\ge2k\), respectively. This proves the claimed finite-volume bound.

At fixed \(0<T\le K_\rho^{-1}\) every field with \(0\le H\le (K_\rho T)^{-1/A_\rho}-1\) satisfies the temperature condition of \eqref{de:power}, and at fixed \(H\) the size threshold is finite. This proves \eqref{single:field}.
\finishproof{Lemma~\ref{thm:growing}}

\beginproof{Theorem~\ref{thm:dense}}
\emph{The lower bound on \(W_N\).} It is contained in Lemma~\ref{thm:growing}. 
For a fixed finite $H_\text{max}\ge0$ take
\[
 a=c_\rho(1+H_\text{max})^{-m_\rho},\quad T_0=K_\rho^{-1}(1+H_\text{max})^{-A_\rho},
 \quad N_0>K_\rho(1+H_\text{max})^{A_\rho/4}.
\]
Applying \eqref{de:power} at the actual \(H\), and using \(1+H\le1+H_\text{max}\), yields
\begin{equation}\label{de:conclusion}
 W_N\ge aT\qquad(0<T\le T_0,\ 0\le H\le H_\text{max},\ N\ge N_0).
\end{equation}

Use \(aT\le W_N\) from \eqref{de:conclusion}. Let \(B\) be a common spatial constant in the internal units of the two geometries, with ring variance coefficient one. For the upper bound on \(1-u_N\), apply Lemma~\ref{sp:lockprop} at inverse temperature \(\beta\) on the ring and \(\beta/\sqrt{c_{\mathrm{tree}}}\) on the hierarchy, keeping \(h=\beta H\) fixed. The resulting bounds are \(BT\) and \(B\sqrt{c_{\mathrm{tree}}}\,T\). Thus with \(C=B\max\{1,\sqrt{c_{\mathrm{tree}}}\}\) we have \(1-u_N\le CT\) in both geometries. Since \(q^4\le q^2\), we have \(W_N\le u_N-u_N^2\le1-u_N\).
For \(A=|q|\), write \(\bar A=\Es A\). The inequalities \(|\bar{q}_N|\le\bar A\) and \(u_N\le\bar A\) imply
\[
 \Var_* A=u_N-\bar A^2\le V_N,\qquad
 \Var_* A\le 1-u_N.
\]
Centering \(A^2\) at \(\bar A^2\) gives
\[
 W_N\le\Es(A^2-\bar A^2)^2\le4\Es(A-\bar A)^2.
\]
Apply Lemma~\ref{lem:thermal} to \(A\). Together with total variance, this yields
\(W_N/8\le\mathcal T_N\le\Var_* A\le CT\).

For the gap estimate take \(x,y\in[0,1]\) and let \(I\) be either indicator
\(\ind_{\{|x-y|>\epsilon\}}\) or \(\ind_{\{|x-y|\ge\epsilon\}}\).
Put \(D=(1-x^2)+(1-y^2)\). Since \(|x-y|\le D\) and \(|x-y|\le1\), in both cases
\[
 (x-y)^2\le I+\epsilon D,\qquad \epsilon I\le D.
\]
Indeed, when \(I=0\) the gap is at most \(\epsilon\), and when \(I=1\) it is at least \(\epsilon\).
Use \(x=|q_{12}|\), \(y=|q_{34}|\). At fixed disorder the two variables are independent with the same law, so averaging their squared difference gives \(2\mathcal T_N\). Consequently
\[
 2\mathcal T_N\le\Es I+2\epsilon(1-u_N),\qquad
 \epsilon\Es I\le2(1-u_N).
\]
Substitute \(\epsilon=a/(16C)\) to obtain the lower bound \(aT/8\) and the upper bound \(32C^2 T/a\) for each event in \eqref{eq:gap}. The strict indicator is pointwise bounded by the inclusive one. Summing with the nonnegative Gibbs weights and integrating over disorder gives the middle inequality.
\finishproof{Theorem~\ref{thm:dense}}

\lemmasof{2}
\section{Proof of Theorem \ref{thm:high}: concentration, and the edge of the phase}\label{sec:prooftwo}

\subsection{The theorem}
We recall the definition \eqref{eq:edge}: $H_+(T)$ is the supremum of the fields where $\liminf_NV_N>0$.
\begin{recall}{Theorem~\ref{thm:high} (concentration, and the edge of the phase).}
Let \(K(h)=\E_z\sech^4(hz)\) for a standard normal \(z\). In every volume,
\begin{equation*}\tag{\ref{eq:highdense}}
 \beta^2 S_\infty K(\beta H)<1\quad\Longrightarrow\quad
 V_N\le\frac5N\,\frac{K(\beta H)}{1-\beta^2 S_\infty K(\beta H)} .
\end{equation*}
In particular \(T>\sqrt{S_\infty}\) suffices for concentration at all fields, since \(0\le K(h)\le1\).

With the definition \eqref{eq:edge}, in both models
\begin{equation*}\tag{\ref{eq:edgedense}}
 \lim_{T\downarrow0}H_+(T)=+\infty,\qquad
 H_+(T)\le\frac{4S_\infty}{3\sqrt{2\pi}\,T}\quad(T>0).
\end{equation*}
More precisely, there are constants \(A_\rho>1\) and \(K_\rho\ge1\), common to both geometries, such that for \(0<T\le K_\rho^{-1}\)
\begin{equation*}\tag{\ref{single:edge}}
 H_+(T)\ge (K_\rho T)^{-1/A_\rho}-1 .
\end{equation*}
\end{recall}

\subsection{What it means}
The first part says that at high temperature, or in a strong field, there is only one state: the variance of the overlap is of order $1/N$, as for independent spins. The transition temperature in zero field, if we define it as the end of the region with fluctuations, is at most $\sqrt{S_\infty}$.

The meaning of the function $K(h)$ is simple. A strong field blocks the spins. A spin can respond only if its local field is of order $T$. The local random field has a standard deviation $H$, so that the fraction of free spins is of order $T/H$. This is the origin of the behavior $K(h)\simeq{\rm const}/h$ with $h=H/T$. Only the free spins transmit the correlations. The condition $\beta^2S_\infty K(\beta H)<1$ says that a perturbation decreases when it goes from one spin to the next ones. If we put $K\simeq{\rm const}\,T/H$, the condition becomes $H>{\rm const}/T$.

The second part follows by comparing the first with Theorem~\ref{thm:dense} and its lemmas.
\say{At every fixed $H$ there are fluctuations at low temperature, and there are no fluctuations at high temperature. So there is a transition in a field, for all $1<\rho<2$.}
In the droplet picture there is no transition in a field. We do not know if the transition line is unique: in \eqref{eq:edge} we consider the largest field where there are fluctuations. The situation is shown in Figure~\ref{fig:phase}.

\subsection{The lemmas}
Define \(m=\av{\boldsymbol{\sigma}}\), \(C_{ij}=\av{\sigma_i\sigma_j}-m_i m_j\) and the spin glass susceptibility \(\chi_N=N^{-1}\E\tr C^2\).

\begin{lemma}[Overlap and susceptibility]\label{lem:sus}
At every \(T\), \(H\) and \(N\)
\begin{equation}\label{eq:sus}
 V_N\le \frac{5\chi_N}{N} .
\end{equation}
\end{lemma}

\begin{lemma}[Bound on the susceptibility]\label{lem:pin}
If \(\beta^2S_\infty K(\beta H)<1\), then in every volume
\begin{equation}\label{eq:chi}
 \chi_N\le\frac{K(\beta H)}{1-\beta^2S_\infty K(\beta H)} .
\end{equation}
\end{lemma}

\emph{In words.} The variance of the overlap contains a thermal part, which is exactly $\chi_N/N$ plus other correlations, and a part that comes from the disorder; the last is controlled by the thermal one, as in Lemma~\ref{lem:thermal}. The bound on the susceptibility is found by pinning one spin at a time. The proofs are in Appendix~\ref{app:high}.

\subsection{The proof}

\beginproof{Theorem~\ref{thm:high}}
\emph{Concentration.} Insert \eqref{eq:chi} in \eqref{eq:sus}. This is \eqref{eq:highdense}.

\emph{The edge.} 
For the upper bound take \(h>0\). The normal law of variance \(h^2\) has density bounded by \(1/(\sqrt{2\pi}\,h)\). The primitive \(\tanh x-\tanh^3 x/3\) lies in \([-2/3,2/3]\). This bounds the integral of \(\sech^4 x\) on every finite interval by \(4/3\), and hence gives \(K(h)\le4/(3\sqrt{2\pi}\,h)\). Thus every field above the ceiling satisfies \eqref{eq:highdense} and \(V_N\to0\). This proves boundedness of the set in \eqref{eq:edge}. For divergence fix any real \(y\) and set \(H_\text{max}=|y|+1\). Theorem~\ref{thm:dense} at \(H=H_\text{max}\) gives \(V_N\ge aT/4\) eventually in volume for each sufficiently small positive \(T\). The supremum is therefore at least \(H_\text{max}\ge y\) at all such temperatures.

\emph{The lower bound.} For \(0<T\le K_\rho^{-1}\) set \(H_*=(K_\rho T)^{-1/A_\rho}-1\).
Every \(0\le H\le H_*\) satisfies the temperature condition of \eqref{de:power}. At fixed
\(H\) the size threshold is finite, so the lower bound survives
\(\liminf_N\). If \(H_*>0\), apply \(V_N\ge W_N/4\) there. Thus
\(H_*\) belongs to the set in \eqref{eq:edge}, also when \(H_*=0\)
by definition. The upper bound that we have just proved says that this set is bounded,
so \(H_+(T)\ge H_*\) in both models. This proves \eqref{single:edge}.
\finishproof{Theorem~\ref{thm:high}}

\lemmasof{3}
\section{Proof of Theorem \ref{thm:rate}: an explicit exponent}\label{sec:rate}

\subsection{The theorem}
\begin{recall}{Theorem~\ref{thm:rate} (an explicit exponent for \(\rho<4/3\)).}
If \(1<\rho<4/3\), there exist \(b_\rho,c_\rho>0\) such that at every sufficiently large \(\beta=1/T\) and for every field in the interval
\begin{equation*}\tag{\ref{eq:rate}}
 0\le H\le b_\rho\,\beta^{(4-3\rho)/(3\rho-2)}
              (\log\beta)^{-(2-\rho)/(3\rho-2)},
\end{equation*}
both geometries satisfy \(\liminf_N V_N\ge c_\rho/[\beta^2(1+H)^2]\).
\end{recall}

\subsection{What it means}
Theorem~\ref{thm:high} says that the edge of the phase grows at least as a power of $1/T$, but it does not tell us the power. Here we have an explicit lower bound on the edge, $H_+(T)\ge b_\rho\,T^{-\omega}$ up to logarithms, with
\[
 \omega=\frac{4-3\rho}{3\rho-2} .
\]
When $\rho\to1$ the exponent $\omega$ goes to one, which is also the exponent of the upper bound \eqref{eq:edgedense}: near $\rho=1$ the two exponents are nearly the same. When $\rho\to4/3$ the exponent goes to zero, and the theorem gives no information on large fields. This does not mean that the phase changes at $\rho=4/3$. In Theorem~\ref{thm:dense} and in Theorem~\ref{thm:high} nothing special happens at this value.

The price for the simplicity is that the bound on the variance, of order $T^2/(1+H)^2$, is weaker than that of Theorem~\ref{thm:dense}. The proof does not use the induction on the groups of marks. The restriction on \(\rho\) enters only in the choice of the window at the end of the argument.

\subsection{The lemmas}
Write \(D_i^{rs}=\ind_{\{\sigma_i^r\ne\sigma_i^s\}}\). Our reference density is the global mean
\[
 t=\frac1N\sum_i\Es D_i^{12}=\frac{1-\bar{q}_N}{2}.
\]
In particular \(t\le1\). Let \(S\) be the larger of the two infinite row bounds in \eqref{eq:row}. Write \(\phi\) for the standard normal density and set
\[
 u_*=\phi(4)\frac{2}{(2\exp(1))^2},
 \qquad a_0=\frac{u_*}{4(1+2S)}.
\]

\begin{lemma}[Density of the differences]\label{lem:density}
For \(\beta\ge1\) and \(H\ge0\)
\begin{equation}\label{eq:activity}
 t_0:=\frac{a_0}{\beta(1+H)}\le t\le1 .
\end{equation}
\end{lemma}

\emph{In words.} Two replicas are different at least on a fraction of the sites of order $T/(1+H)$. This is a consequence of the spins that have a local field of order $T$.

Take the initial aligned window \(B\) of length \(L=2k\), where \(k\) is now a dyadic integer and \(2k\le N\). Define
\[
 n_{rs}=\sum_{i\in B}D_i^{rs},\qquad
 D_L=\Es(q_B-q)^2,\qquad
 V_L^{\rm loc}=\Es(q_B-\bar{q}_N)^2.
\]
Applying \((a+b)^2\le2a^2+2b^2\) to \(q_B-\bar{q}_N=(q_B-q)+(q-\bar{q}_N)\) gives
\[
 V_L^{\rm loc}\le 2D_L+2V_N .
\]
Set \(r=tL\). Since \(q_B=1-2n_{12}/L\),
\[
 \Es(n_{12}-r)^2=L^2 V_L^{\rm loc}/4.
\]
This choice of the reference density does not require the mean overlap in each window to be known.

Among three replicas let \(A_j\) be the set of sites in \(B\) where replica \(j\) alone carries the minority spin. Write \(E_{12}=\{n_{12}\le2r\}\) and \(Y=\ind_{E_{12}}|A_1||A_2|\).

\begin{lemma}[Three replicas]\label{lem:types}
With the previous definitions
\[
 \Es Y\ge \frac{r^2}{16}-3L^2V_L^{\rm loc} .
\]
In particular \(V_L^{\rm loc}\le t^2/192\) implies \(\Es Y\ge r^2/32\).
\end{lemma}

\emph{In words.} If the overlap of the window does not fluctuate, each pair of replicas is different on about $r=tL$ sites. Then with three replicas there are about $r/2$ sites where the first is the odd one, and about $r/2$ sites where the second is the odd one.

\begin{lemma}[A Gaussian test]\label{lem:test}
Suppose \(w>0\) is a lower bound on the dimensionless amplitudes \(b_{ij}=\beta\sqrt{v_{\{i,j\}}}\) inside \(B\). Then
\begin{equation}\label{eq:minority}
 V_L^{\rm loc}\le t^2/192,\quad tL\ge1
 \quad\Longrightarrow\quad w^2 t L\le1536(1-\log t).
\end{equation}
\end{lemma}

\emph{In words.} The product of the two numbers of the previous lemma can be written as the average of an energy, which is a sum of couplings with signs. If the sites that are different are few, there are few ways to choose them, and this energy cannot be large. So a window where the overlap does not fluctuate cannot be too large. The proofs of the three lemmas are in Appendix~\ref{app:three}.

\subsection{The proof}

\beginproof{Theorem~\ref{thm:rate}}
Set
\[
 \gamma=1-\rho/2,\qquad \kappa=\frac{\rho-1}{1-\rho/2}.
\]
Here \(0<\kappa<1\) exactly in the range \(1<\rho<4/3\) under consideration. For \(L=2k\), Lemma~\ref{sp:lockprop} gives \(D_L\le K\beta^{-1}k^{-\gamma}\) with a common constant \(K\). We may take
\[
 w=\beta c\,k^{-\rho/2},\qquad
 c=\min\left\{2^{-\rho/2},
 \frac{\sqrt{(1-2^{1-\rho})/2}}{\sqrt{c_{\mathrm{tree}}}}\right\}>0 .
\]
Indeed, every pair in the ring window is at distance at most \(2k\). In the tree window each pair receives the increment from the common level \(2k\).

Choose
\[
 A=\max\{1,1/a_0,768K/a_0^2\},\qquad
 C_*=\frac{4608(2A)^\kappa}{2c^2a_0},\qquad b_\rho=\frac1{4(C_*+1)}.
\]
Let \(f(\beta)=(\beta^{1-\kappa}/\log\beta)^{1/(1+2\kappa)}\), the factor multiplying \(b_\rho\) in \eqref{eq:rate}.
For large \(\beta\), \(1\le b_\rho f(\beta)\), \(f(\beta)\le\beta\), and \(1-\log a_0\le\log\beta\). Throughout \eqref{eq:rate} we therefore have \(1+H\le2b_\rho f(\beta)\le\beta\), and
\[
 C_*(1+H)^{1+2\kappa}\log\beta
 \le C_*(2b_\rho)^{1+2\kappa}\beta^{1-\kappa}<\beta^{1-\kappa}.
\]
The strict inequality follows from \(2b_\rho\le1\) and \(2C_*b_\rho<1\).
Also \eqref{eq:activity} gives \(1-\log t\le3\log\beta\).

Take the first dyadic \(k\) with \(k^\gamma\ge A\beta(1+H)^2\). Since \(2^\gamma\le2\),
\[
 A\beta(1+H)^2\le k^\gamma\le2A\beta(1+H)^2.
\]
The lower bound and \(k^\gamma\le k\) ensure \(tL\ge t_0(2k)\ge1\) and
\[
 D_L\le\frac{K}{A\beta^2(1+H)^2}\le\frac{t_0^2}{768}.
\]
Suppose \(V_N<t_0^2/768\). Since \(t_0\le t\), we have
\[
 V_L^{\rm loc}\le 2D_L+2V_N\le \frac{4t_0^2}{768}\le\frac{t^2}{192}.
\]
Thus both hypotheses of \eqref{eq:minority} hold. But
\(k^{\rho-1}=(k^\gamma)^\kappa\le(2A)^\kappa\beta^\kappa(1+H)^{2\kappa}\), so
\[
 \begin{aligned}
 w^2 t L
 &\ge\frac{2c^2a_0\beta}{(1+H)k^{\rho-1}}\\
 &\ge\frac{2c^2a_0}{(2A)^\kappa}
       \frac{\beta^{1-\kappa}}{(1+H)^{1+2\kappa}}
 >4608\log\beta\ge1536(1-\log t).
 \end{aligned}
\]
This contradicts \eqref{eq:minority}. We conclude \(V_N\ge t_0^2/768\) in both geometries as soon as \(N\ge2k\). The window depends only on \(\rho,\beta,H\), so taking the lower limit proves the theorem with \(c_\rho=a_0^2/768\).
\finishproof{Theorem~\ref{thm:rate}}

\section{Conclusions}\label{sec:conclusions}

We have considered two spin glass models with interactions that decrease with the distance, the Dyson hierarchical model and the one-dimensional ring of Kotliar, Anderson and Stein. We have proved that at low temperature the overlap fluctuates in the infinite-volume limit, for all $1<\rho<2$, in zero field and in a Gaussian random field. In this sense replica symmetry is broken, also in the region $\rho>4/3$ where the critical behavior is not that of mean-field theory.

The same two estimates control the low-temperature region. First, the mean squared difference between the overlap of a window of size $L$ and that of the whole system is at most $C_\rho TL^{-(1-\rho/2)}$. Second, the places where two replicas are different come in groups that are large enough to give $\Var_*(q^2)\ge aT$. In the proof we fix a large window before we lower the temperature. For this reason we have only one threshold on the volume for the whole low-temperature interval at bounded $H$.

The conclusions on $P(q)$ depend on the observable. At $H=0$ the variance of the signed overlap goes to one when $T\to0$, while the average thermal variance of $|q|$ is of order $T$. At fixed $H>0$ both are of order $T$. A variance that is different from zero at any small positive temperature is compatible with a variance that goes to zero with $T$. The gap in the four-replica experiment does not depend on $T$; only its probability goes to zero.

At high temperature, or in a strong field, the variance of the overlap is $O(1/N)$. The upper edge of the region with fluctuations diverges on cooling: it is at least $(K_\rho T)^{-1/A_\rho}-1$ and at most $4S_\infty/(3\sqrt{2\pi}\,T)$.

Many physical and mathematical questions remain open. We mention some of them.
\begin{itemize}
\item What is the true growth law of the edge when $T\to0$?
\item Is there only one transition line, and are the fluctuations monotonic in $T$ and in $H$?
\item What is the form of $P(q)$? Is the infinite-volume limit unique? Is it ultrametric?
\item Can one replace the Gaussian random field with a uniform field? The Gaussian law of the field is used in many points of the proof.
\end{itemize}

\appendix
\section{Tools: variances, and Lemma \ref{lem:tangent}}\label{app:tools}
\subsection{The sum of the variances}
We prove \eqref{eq:row}. For the ring, the two orientations give at most two sites at each distance.
For the hierarchy put \(p=2^{1-\rho}\) and \(b=\beta/\sqrt{c_{\rm tree}}\), where \(c_{\rm tree}=(2^{\rho-1}-1)/(1-2^{-\rho})\).
Include the formal diagonal in the dyadic variance array and let \(D\) denote its diagonal entry in exponent units. Write \(B=\beta^2\sum_{j\ne i}v_{\{i,j\}}\). At level \(a+1\) the increment per site in a common block is \(b^2(1-p)p^a/2^{a+1}\). There are \(2^{a+1}\) sites including the chosen site. Summing from \(a=0\) to \(n-1\) gives
\[
 B+D\le b^2(1-p^n),\qquad (2-p)D=b^2(1-p)\big(1-(p/2)^n\big).
\]
Since \((p/2)^n\le p^n\), subtraction gives \(B\le b^2/(2-p)=\beta^2 S_\infty\). The added diagonal has no role in the Gibbs weight.

\subsection{Concavity in the variances}\label{sp:concavity}

\beginproof{Lemma~\ref{lem:tangent}}
Write \(\widehat{\mathcal F}(v)\) for the expected log partition
function of \(\sum_i\sqrt{v_i}\,g_i X_i(\boldsymbol{\sigma})\), where the \(X_i\)
are spin products and the \(g_i\) are independent standard normals.
The empty product and repeated features are allowed. For \(v,v'\ge0\)
take the segment \(v(s)=(1-s)v+sv'\), and set
\(b_i(s)=\sqrt{v_i(s)}\) and \(F(s)=\widehat{\mathcal F}(v(s))\).
A coordinate vanishing at both ends is constant zero. All other
amplitudes are smooth in the open segment. There
\(b_i\ddot b_i=-\dot b_i^2\).

Let \(Y(\boldsymbol{\sigma})=\sum_i b_i g_i X_i(\boldsymbol{\sigma})\) and
\(\Delta_i=X_i(\boldsymbol{\sigma}^1)-X_i(\boldsymbol{\sigma}^2)\).
Differentiating twice, with \(\Es\) now taken at \(s\), gives
\[
 F''(s)=\E\av{\ddot Y}
   +\frac12\Es\left(\sum_i\dot b_i g_i\Delta_i\right)^2 .
\]
On each compact interior segment finite spin sums and Gaussian
moments justify the differentiations. Integration by parts in \(g_i\)
and \(X_i^2=1\) give the cancellation
\[
 \E\av{\ddot Y}
 =\sum_i \ddot b_i b_i(1-\E\av{X_i}^2)
 =-\frac12\Es\sum_i\dot b_i^2\Delta_i^2 .
\]

Given the two spins the potential of the Gaussian coordinates is
\[
 V(g)=\tfrac12|g|^2+2\log Z(g)
 -\sum_i b_i g_i[X_i(\boldsymbol{\sigma}^1)+X_i(\boldsymbol{\sigma}^2)]
\]
up to an additive constant. Its Hessian dominates \(I\) by convexity
of \(\log Z\). Multiplying the spin at each site \(k\) by
\(\sigma_k^1\sigma_k^2\) exchanges the two configurations. The
corresponding sign change of \(g_i\) by
\(X_i(\boldsymbol{\sigma}^1)X_i(\boldsymbol{\sigma}^2)\) preserves \(V\) and reverses the sign
of \(\sum_i\dot b_i g_i\Delta_i\). Its conditional mean is zero.
We use the Brascamp-Lieb inequality~\cite{bl}
\begin{equation}\label{sp:BL}
 \Var_\nu f\le\int(\nabla f)^\top(\nabla^2 V)^{-1}\nabla f\,\dd\nu,
 \qquad \dd\nu\propto e^{-V}\dd g .
\end{equation}
Here \(V\) is twice continuously differentiable with positive definite
Hessian and finite normalizing integral. The test is continuously
differentiable and square integrable with finite inverse-Hessian energy.
For this linear test the right side is at most \(\sum_i\dot b_i^2\Delta_i^2\).
Averaging proves \(F''\le0\).

Continuity of \(F\) up to both ends follows by domination with a
constant plus a finite sum of absolute Gaussian coordinates. For the
first derivative, the same integration by parts gives
\[
 F'(s)=\frac12\sum_i(v_i'-v_i)(1-\E\av{X_i}_s^2).
\]
The right side has a limit at zero by bounded convergence. The mean
value theorem on \([0,s]\) identifies this limit with \(F'(0+)\).
Concavity on the closed segment therefore gives
\[
 \widehat{\mathcal F}(v')-\widehat{\mathcal F}(v)
 \le\frac12\sum_i(v_i'-v_i)(1-\E\av{X_i}_0^2).
\]
This is \eqref{sp:tangent}.
\finishproof{Lemma~\ref{lem:tangent}}

\section{A window follows the system: Lemmas \ref{sp:comparison} and \ref{sp:lockprop}}\label{app:window}
We use the notation of Section~\ref{sec:spatial}.
\subsection{The comparison of the two free-energies}
With \({\bf 1}_B\) the column
indicator of \(B\), put
\[
 K_j=\frac1{d_j\,j}\sum_{B\in\mathcal W_j}{\bf 1}_B{\bf 1}_B^\top,
 \qquad Q_j=\frac1{b_j}\sum_{B\in\mathcal W_j}q_B^2,\qquad
 U_j=\Es Q_j.
\]
Write \(\tau_i=\sigma_i^1\sigma_i^2\). The matrix \(K_j\) is
positive semidefinite, has nonnegative entries and has row sums one.
We have \(Q_j=\tau^\top K_j\tau/N\). The average of the \(q_B\)
is \(q\), hence \(Q_j\ge q^2=Q_N\). Spatial symmetry of the joint
law and expansion of the square give, for each fixed window,
\begin{equation}\label{sp:identity}
 \Es[(q_B-q)^2]
 =\Es\!\left[\frac1{b_j}\sum_{C\in\mathcal W_j}(q_C-q)^2\right]
 =U_j-u_N .
\end{equation}

\beginproof{Lemma~\ref{sp:comparison}}
For \(L=N\) the gap is zero, so suppose \(L<N\). Use independent
copies of the two added processes. Along the interpolation with
added exponent
\(\sqrt{(1-s)\lambda}\,\spX_L+\sqrt{s\lambda}\,\spX_N\),
Gaussian integration by parts gives the derivative
\(\lambda\,\E\av{Q_L-q^2}_s/4\). Indeed the two covariances agree
on the diagonal, and their difference at two replicas is
\(N(q^2-Q_L)/2\). Since \(0\le Q_L-q^2\le1\), this proves both the
lower bound and the upper bound \(\lambda/4\). It remains to prove
the sharper bound in \eqref{sp:window}.

\subsubsection{An interpolation on a finite grid}\label{sp:grid}

The two paths start at the comparison free-energies per spin \(\mathcal F_L\) and \(\mathcal F_N\) and end at
a common value for each fixed profile. The time \(x\) below runs from
zero to one. Write
\[
 c=\lambda x,\qquad J=\lceil 2\lambda L\rceil,\qquad
 \delta=1/J,\qquad r_i=i\delta\quad(0\le i\le J).
\]
A profile is a probability vector \(\mu=(\mu_0,\ldots,\mu_J)\).
Put \(a(r)=\sum_{r_i\le r}\mu_i\), \(a_i=a(r_i)\). For
\(\ell=L,N\) and a field \(y\in\mathbb R^N\), define
\begin{align*}
 \Phi(1,y)&=\log\sum_{\boldsymbol{\sigma}}
  \exp\{G(\boldsymbol{\sigma})+\sqrt{(1-x)\lambda}\,\spX_\ell(\boldsymbol{\sigma})+y\cdot\boldsymbol{\sigma}\},\\
 \Phi(r_i,y)&=\frac1{a_i}\log\E_z
  \exp\{a_i\Phi(r_{i+1},y+\sqrt{c\delta}\,z)\},\qquad i<J .
\end{align*}
Each \(z\) has the standard Gaussian law in \(\mathbb R^N\).
At zero height take ordinary expectation. We suppress \(x,\ell,\mu\)
in the potentials. Set
\[
 F_\ell(x,\mu)=\frac{\E\Phi(0,0)}{N}
 -\frac{\lambda x}{4}\sum_{i<J}a_i(r_{i+1}^2-r_i^2),
 \qquad f(x)=\min_\mu F_L(x,\mu).
\]
For \(\ell=N\) we use the single global window in the path formulas.
The minimum is taken after averaging over disorder. The finite
recursion is continuous in the profile on its compact simplex. The
zero-height extension follows from differentiating the logarithm of
the moment generating function at zero. At \(x=0\) each field step
has zero variance. At \(x=1\) the window term vanishes. We have
\begin{equation}\label{sp:ends}
 F_\ell(0,\mu)=\mathcal F_\ell,\qquad F_L(1,\mu)=F_N(1,\mu).
\end{equation}

\paragraph{The path law.}
In the derivative and fluctuation calculations we fix \(0<x<1\).
Let \(y_0=0\). For a grid step \([r,v]\) of height \(a\),
put \(y_v=y_r+\sqrt{c(v-r)}z\) and weight the Gaussian law of \(z\) by
\[
 \exp\{a[\Phi(v,y_v)-\Phi(r,y_r)]\}.
\]
This is a probability kernel by the recursion. To insert a point
inside a cell first compute the potential there from its right
endpoint. Splitting the cell leaves the original kernel on its endpoints
unchanged. The weights telescope and independent Gaussian increments
add. This construction needs only finitely many times in each calculation.

Draw the terminal spin vector \(S\) from the Gibbs law at \((1,y_1)\).
Let \(\spG_r\) contain all the initial disorder and the increments
through \(r\), before sampling \(S\). We write \(\E_r,\Cov_r\)
for conditional expectation and covariance given \(\spG_r\). Define
\[
 m_r=\nabla_y\Phi(r,y_r),\qquad
 \spA_r=\nabla_y^2\Phi(r,y_r),\qquad
 \spC_r=\Cov_r(S),\qquad
 \Gamma(r)=\frac1N\E|m_r|^2 .
\]
The first derivative of the logarithmic average is the weighted mean
of the next derivative. Its second derivative acquires the covariance
of the first derivative times the height. The third line below follows
by expanding the conditional covariance. For successive nodes,
\begin{equation}\label{sp:rec}
 \begin{aligned}
 m_r&=\E_r m_v=\E_r S,\\
 \spA_r&=\E_r\spA_v+a\Cov_r(m_v),\\
 \spC_r&=\E_r\spC_v+\Cov_r(m_v).
 \end{aligned}
\end{equation}
The derivative formulas also hold on splitting a cell. In particular
\(\Gamma\) is nondecreasing. At the terminal node \(\spA_1=\spC_1\).
Induction using the increasing heights gives, on each window \(B\)
of length \(L\) at every node,
\[
 a(r)\spC_{r,B}\preceq\spA_{r,B}\preceq\spC_{r,B}\preceq LI .
\]
For the last inequality use \(\tr\spC_{r,B}\le L\).
On the local path, symmetry and the multiplicity identity give
\(\E|m_{r,B}|^2/L=\Gamma(r)\), including at inserted times.

The bounds that justify the differentiations and the exchange of limits in the recursion are in Section~\ref{app:regularity}.

\paragraph{Derivative of a fixed profile.}
At \(r_i\) take two independent continuations given \(\spG_{r_i}\).
Write \(q_{B;r_i}\) for the resulting overlap in \(B\) and put
\[
 B_i=\frac1{b_\ell}\sum_{B\in\mathcal W_\ell}\E q_{B;r_i}^2,
 \qquad \Gamma_i=\Gamma(r_i).
\]
The corresponding average first moment is \(\Gamma_i\). We show
\begin{equation}\label{sp:deriv}
 \partial_x F_\ell(x,\mu)=\frac{\lambda}{4}\spD_\ell(x,\mu),
 \qquad
 \spD_\ell(x,\mu)=\sum_{i=0}^J\frac{\mu_i}{b_\ell}
 \sum_{B\in\mathcal W_\ell}\E[(q_{B;r_i}-r_i)^2] .
\end{equation}

First consider the coordinates \(g_e\) appearing in \(\spX_\ell\),
writing \(\spX_\ell=\sum_e g_e X_e\), including the scalar coordinates.
Denote by \(T_i\) the expected trace of the Hessian of \(\Phi(r_i,y_{r_i})\)
in these coordinates with \(y_{r_i}\) held fixed, and by \(D_i\) the
expected squared norm of the corresponding gradient. Each component
of this gradient is \(\sqrt{(1-x)\lambda}\,\E_{r_i}X_e(S)\).
The covariance formula for \(\spX_\ell\) applied to the two
continuations gives
\[
 D_i=(1-x)\lambda N B_i/2,\qquad T_J+D_J=(1-x)\lambda N/2.
\]
The same differentiation of a weighted step as in \eqref{sp:rec}
gives \(T_i+a_iD_i=T_{i+1}+a_iD_{i+1}\). Summing yields
\(T_0=(1-x)\lambda N(1-\sum_i\mu_i B_i)/2\).
The derivative of the terminal coefficient propagated through the
steps contributes \(-\E\sum_e g_e\partial_{g_e}\Phi(0,0)/[2N(1-x)]\).
Gaussian integration by parts makes this
\(-T_0/[2N(1-x)]=-\lambda(1-\sum_i\mu_iB_i)/4\).

For the field increments write \(h_i=N^{-1}\E\tr\spA_{r_i}\).
The derivative of \(\omega_x=\sqrt{\lambda x\delta}\) contributes
\(\omega_x'\E[z\cdot m_{r_{i+1}}]/N\) per step, where \(z\) is
its standardized increment. Integration by parts differentiates
the magnetization and the tilt, giving
\[
 \frac{\omega_x'\omega_x}{N}\E\big[\tr\spA_{r_{i+1}}
       +a_i|m_{r_{i+1}}|^2\big]
 =\frac{\lambda\delta}{2}(h_{i+1}+a_i\Gamma_{i+1}).
\]
By \eqref{sp:rec}, \(h_i+a_i\Gamma_i=h_{i+1}+a_i\Gamma_{i+1}\)
and \(h_J+\Gamma_J=1\). Hence \(h_i+a_i\Gamma_i
=1-\sum_{j>i}\mu_j\Gamma_j\). Summing the increments gives
\(\lambda(1-\sum_i\mu_i r_i\Gamma_i)/2\).
Lastly the explicit correction contributes
\(-\lambda(1-\sum_i\mu_i r_i^2)/4\) by summation by parts.
The three contributions add to
\(\lambda\sum_i\mu_i(B_i-2r_i\Gamma_i+r_i^2)/4\).
This is \eqref{sp:deriv} and \(0\le\spD_\ell\le4\).

\subsubsection{Optimality and the response inside a window}
Fix a profile attaining \(f(x)\), with \(0<x<1\). Call a node
occupied if its mass is positive. For a cell \([r,s]\), vary the
height \(a\) at fixed incoming field and upper potential. We claim
\begin{equation}\label{sp:height}
 \partial_a\Phi(r,y_r)=\frac c2\int_r^s\E_r |m_v|^2\,\dd v .
\end{equation}

Here is the computation in units of Gaussian variance. Put \(U=c(s-r)\),
let \(F\) be the potential at \(s\) and write
\[
 H(t,y)=\frac1a\log\E_z e^{a F(y+\sqrt{U-t}\,z)}
 \quad(0\le t\le U),\qquad H_0=H(0,y_r),
\]
using expectation at \(a=0\). Define
\[
 \phi_a(q)=
 \begin{cases}
  e^{aq}q/a,&a\ne0,\\
  q^2/2,&a=0,
 \end{cases}
 \quad
 A(t)=e^{-aH_0}\E_z\phi_a(H(t,y_r+\sqrt t\,z)).
\]
For \(a\ne0\), \(A(U)-A(0)=(\E_r F(y_s)-H_0)/a\),
the height derivative. For \(a=0\) it is half the variance of
\(F(y_r+\sqrt U\,z)\), again the derivative by expansion at zero.
On the interior the Gaussian convolution gives
\(2\partial_t H=-\Delta_y H-a|\nabla_y H|^2\).
Differentiating \(A(t)\) and integrating the outer Gaussian
displacement by parts yields
\[
 2A'(t)=e^{-aH_0}\E_z
 \left[(\phi_a''(H)-a\phi_a'(H))|\nabla_y H|^2\right].
\]
The coefficient in parentheses is \(e^{aH}\) in both cases. This
is the split transition weight after normalization. Its average
against the squared gradient is continuous up to the two endpoints
by the bounds of Section~\ref{app:regularity}. Integration and the change \(t=c(v-r)\)
prove \eqref{sp:height}.

Earlier steps average each variation. Differentiating the correction
and summing the cell integrals, the right derivative towards a
competing grid law \(\widetilde\mu\) is
\[
 \frac c2\sum_i(\widetilde\mu_i-\mu_i)\Psi(r_i),\qquad
 \Psi(r)=\int_r^1(\Gamma(v)-v)\,\dd v .
\]
Taking each point mass in turn shows that \(\Psi(r_i)\) is at least
its \(\mu\)-average for every \(i\), with equality on the support.
For occupied \(r<1\), comparison with the right neighbor gives
\(\int_r^{r+\delta}(\Gamma(v)-v)\,\dd v\le0\).
The comparison on the left gives the reverse inequality on
\([r-\delta,r]\) when \(r>0\). Monotonicity then implies
\begin{equation}\label{sp:contact}
 |\Gamma(r)-r|\le\frac\delta2,\qquad
 \frac1\delta\int_r^{r+\delta}\Gamma(v)\,\dd v
     \le r+\frac\delta2\quad(r<1).
\end{equation}
At an endpoint the missing inequality follows from
\(0\le\Gamma\le1\). In particular we need no assumption on the initial
magnetization.

Fix an occupied \(r<1\). For \(0<y\le\delta\), put
\(v=r+y\), \(\xi=\sqrt{cy}\). The conditional density of the
standardized increment \(z\) is proportional to
\(\exp\{-|z|^2/2+a(r)\Phi(v,y_r+\xi z)\}\).
Integrating by parts componentwise gives, for \(b=m_v\) or \(b=z\),
\[
 \Cov_r(b,z)=\E_r[\partial_z b]+a(r)\xi\Cov_r(b,m_v).
\]
Use \(b=m_v\) and then \(b=z\) to obtain
\[
 \Cov_r(m_v,z)=\xi\spA_r,\qquad
 \Cov_r(z)=I+a(r)\xi^2\spA_r .
\]
Restrict both vectors to \(B\), and write
\(A=\spA_{r,B}\), \(V=\Cov_r(m_{v,B})\) and \(D=1+cL\delta\).
The joint covariance and the bound \(A\preceq LI\) give
\[
 \begin{pmatrix} V&\xi A\\ \xi A&I+a(r)\xi^2 A\end{pmatrix}\succeq0,
 \qquad I+a(r)\xi^2 A\preceq D I.
\]
Test the block matrix on the columns of
\(\binom{DI}{-\xi A}\) and sum. The resulting trace lies between
zero and
\[
 D^2\tr V-2D\xi^2\tr(A^2)+D\xi^2\tr(A^2).
\]
Hence \(\xi^2\tr(A^2)\le D\tr V\). Taking expectations and using
the first line of \eqref{sp:rec} and symmetry gives
\[
 L[\Gamma(r+y)-\Gamma(r)]
   =\E|m_{v,B}-m_{r,B}|^2
   \ge\frac{cy}{1+cL\delta}\,\E\tr(\spA_{r,B}^2).
\]
The average of the bracket over \(0<y\le\delta\) is at most \(\delta\)
by \eqref{sp:contact}. Since \(cL\delta\le1/2\), we obtain
\(\E\tr(\spA_{r,B}^2)\le3L/c\).
For an occupied terminal node, the same result follows from
\(\E\tr(\spA_{1,B}^2)\le L^2(1-\Gamma(1))\le L^2\delta/2\).
Testing the positive semidefinite difference
\(\spA_{r,B}-a(r)\spC_{r,B}\) against each of \(\spC_{r,B}\)
and \(\spA_{r,B}\) now gives
\begin{equation}\label{sp:trace}
 a(r)^2\E\tr(\spC_{r,B}^2)
 \le a(r)\E\tr(\spA_{r,B}\spC_{r,B})
 \le \E\tr(\spA_{r,B}^2)\le\frac{3L}{c}.
\end{equation}

\subsubsection{Fluctuations of the conditional mean}
Estimate~\eqref{sp:trace} controls the conditional spin covariance.
To control fluctuations of the conditional mean we use the
\emph{same} terminal spin \(S\) at all nodes. For fixed real weights
\(k_i\), set
\[
 Y_r=\frac{S_B\cdot m_{r,B}-|m_{r,B}|^2/2}{L},
 \qquad Z=\sum_i\mu_i k_i Y_{r_i}.
\]
We will need the inequality
\begin{equation}\label{sp:weighted}
 \Var Z\le \frac{1}{L^2}
       \sum_i\mu_i k_i^2\,\E\tr(\spA_{r_i,B}\spC_{r_i,B}).
\end{equation}
Here the variance includes the common disorder, all the increments
and the terminal spin.

Collect all standardized Gaussian coordinates of the disorder and
increments into a vector \(z\). Write \(\Phi_i=\Phi(r_i,y_{r_i})\),
and let \(\ell_s(z)\) be the affine terminal exponent for \(S=s\).
The product of transition weights times the terminal Gibbs weight is
\[
 \exp\left\{\ell_s-\Phi_J+
       \sum_{i<J}a_i(\Phi_{i+1}-\Phi_i)\right\}
    =\exp\left\{\ell_s-\sum_i\mu_i\Phi_i\right\}.
\]
Thus the conditional potential and its Hessian given \(S=s\) are
\[
 V_s(z)=\tfrac12|z|^2-\ell_s(z)+\sum_i\mu_i\Phi_i,\qquad
 D_s=I+\sum_i\mu_i\nabla_z^2\Phi_i.
\]
At node \(i\), give \(y_{r_i}\) an additional shift \(u\) on \(B\).
The resulting \(\Phi_i\) is jointly convex in \((z,u)\). This holds
at the terminal node by convexity of the log sum of exponentials
of affine functions. Each backward step preserves convexity by
H\"older's inequality, or ordinary averaging at zero height.
At \(u=0\) the mixed and \(uu\) blocks of its Hessian are
\(\partial_z m_{r_i,B}\) and \(\spA_{r_i,B}\), respectively.

Set \(d_i=s_B-m_{r_i,B}\), and write
\[
 b_s=L\nabla_z Z
     =\sum_i\mu_i k_i(\partial_z m_{r_i,B})^\top d_i,\qquad
 \mathcal B_s=\sum_i\mu_i k_i^2 d_i^\top\spA_{r_i,B}d_i .
\]
In the gradient the spin \(s\) is fixed. Test the joint Hessians
on \((v,k_i d_i)\) and sum with weights \(\mu_i\). This gives
\[
 v^\top(D_s-I)v+2v^\top b_s+\mathcal B_s\ge0 .
\]
As \(D_s\succeq I\), we may take \(v=-D_s^{-1}b_s\) and obtain
\begin{equation}\label{sp:schur}
 b_s^\top D_s^{-1}b_s+|D_s^{-1}b_s|^2\le\mathcal B_s.
\end{equation}
The scores are bounded, and the right side is integrable by the
bounds on the spins and the Hessian blocks. Thus the hypotheses for
\eqref{sp:BL} hold for the test \(LZ\) at each fixed \(s\).
The gauge transformation by arbitrary site signs acts on all field
coordinates, including every increment, and on each bond by the
product of its endpoint signs. It transforms \(m_r\) and \(S\)
by the same signs, so it leaves \(Z\) invariant. It acts transitively
on the values of \(S\), making \(\E[Z\mid S]\) constant. Applying
\eqref{sp:BL} conditionally therefore gives
\[
 L^2\Var Z=L^2\E[\Var(Z\mid S)]\le\E \mathcal B_S.
\]
Conditioning each term on its own \(\spG_{r_i}\) turns the quadratic
form in \(d_i\) into \(\tr(\spA_{r_i,B}\spC_{r_i,B})\) in
expectation. This proves \eqref{sp:weighted}.

\subsubsection{Averaging to the left and to the right}
We now bound \(\spD_L(x,\mu)\) for the minimizing profile. Fix \(B\) of
size \(L\) and omit the subscript \(B\) on the vectors and matrices
in this subsection. All conditioning still uses the full system.
At an occupied node,
\begin{equation}\label{sp:branch}
 \E[(q_{B;r}-r)^2]
 \le L^{-2}\E\tr(\spC_r^2)+4\Var Y_r+\delta^2/4.
\end{equation}
Indeed, conditional independence of the two continuations gives
\(\E_r q_{B;r}=|m_r|^2/L\) and
\(\E_r q_{B;r}^2=L^{-2}\tr[(\spC_r+m_rm_r^\top)^2]\). Also
\[
 \E Y_r=\Gamma(r)/2,\qquad
 \Var Y_r=L^{-2}\E[m_r^\top\spC_r m_r]
                 +\tfrac14\Var(|m_r|^2/L).
\]
Expanding the square in the second moment and using
\eqref{sp:contact} proves \eqref{sp:branch}.

Put \(M=cL\). For \(M<1\), use \(\spD_L(x,\mu)\le4\). For \(M\ge1\)
put \(s=M^{-1/2}\). The nodes with \(a(r)<s\) have total mass at
most \(s\), hence contribute at most \(4s\). Group the other occupied
nodes according to
\[
 w=2^j,\qquad u=sw^3,\qquad u\le a(r)<8u,
 \qquad j=0,1,\ldots,\quad u\le1 .
\]
Each band has mass at most \(8u\). Divide the \(r\)-axis in this band
into at most \(2w^2\) disjoint intervals of length at most \(w^{-2}\).
The choice of powers balances the fluctuation of an average within
an interval against the cost of replacing a single value by that
average.

\paragraph{Variation within an interval.}
For occupied \(r\le v\) in one band and interval,
\[
 Y_v-Y_r=N_{rv}+\frac{|m_v-m_r|^2}{2L},
 \qquad N_{rv}=L^{-1}(S-m_v)\cdot(m_v-m_r).
\]
The first term is centered conditional on \(\spG_v\), and the second
term is nonnegative. By \eqref{sp:trace} and \(u=sw^3\),
\(\E\tr(\spC_v^2)/L^2\le3/(Mu^2)=3/w^6\).
Since \(w^6\le M\), we have \(\delta\le1/(2M)\le1/(2w^6)\).
It follows from \eqref{sp:rec} and \eqref{sp:contact} that
\[
 \frac{\E|m_v-m_r|^2}{L}
 =\Gamma(v)-\Gamma(r)\le w^{-2}+\delta\le\frac{3}{2w^2}.
\]
Put \(d=m_v-m_r\) and \(\Delta=|d|^2/L\). Conditioning on
\(\spG_v\) gives \(\E N_{rv}^2=L^{-2}\E[d^\top\spC_vd]\).
Sum the nonnegative squares
\((w^2(\spC_v)_{ik}-d_i d_k)^2\) over all ordered pairs to get
\[
 2w^2 L^{-2}d^\top\spC_vd\le
 w^4 L^{-2}\tr(\spC_v^2)+\Delta^2 .
\]
Since \(0\le\Delta\le4\), the expectation of the right side is
at most \(3/w^2+4\cdot3/(2w^2)=9/w^2\).
In particular \(\E N_{rv}^2\le5/w^4\).
Write \(Z_r=Y_r-\E Y_r\). Keeping the sign of the nonnegative
term in the increment gives
\[
 Z_r\le Z_v-N_{rv}+w^{-2}\quad(v\ge r),\qquad
 -Z_r\le -Z_v-N_{vr}+w^{-2}\quad(v\le r).
\]

\paragraph{The mass on each side.}
Let \(b_+(r)\) and \(b_-(r)\) denote the masses in the same interval
and band to the right and left of \(r\), respectively.
Both include the atom at \(r\). Average each of the last two
inequalities over its own side \emph{before} taking the positive
part. For a side \(I\) of mass \(b\), use \(k_i=\ind_{\{r_i\in I\}}\)
in \eqref{sp:weighted}. By \eqref{sp:trace}, with
\(\zeta=1/(Mu)=s/w^3\), we obtain
\[
 \E\left(\sum_{r_i\in I}\mu_i Z_{r_i}\right)^2
 \le\sum_{r_i\in I}\mu_i\frac3{Ma_i}
 \le3\zeta b .
\]
The second moment of the normalized average is therefore at most
\(3\zeta/b\). It is also at most one by Jensen's inequality, since
each \(Y_v\) lies in \([-3/2,1/2]\) by completing the square and
hence has variance at most one. For each sign, square the positive
part after averaging, using \((x+y+z)^2\le3(x^2+y^2+z^2)\).
Bound the squared average noise by the average of its squares.
Summing the two signs gives
\[
 \Var Y_r\le
  3\sum_{\pm}\min\{1,3\zeta/b_\pm(r)\}+36/w^4.
\]
The trace and mesh terms of \eqref{sp:branch} sum to at most
\(4/w^4\). Thus each occupied node in the interval satisfies
\[
 \E[(q_{B;r}-r)^2]\le
  12\sum_{\pm}\min\{1,3\zeta/b_\pm(r)\}+148/w^4 .
\]

\paragraph{Summing the inclusive masses.}
Order the atoms of a single interval from one end. Let \(p_i>0\)
be their masses and \(b_i\) their inclusive cumulative masses.
If \(\sum_i p_i\le 2^n\zeta\), then
\[
 \sum_i p_i\min\{1,3\zeta/b_i\}\le(1+6n)\zeta .
\]
For \(n=0\) use the total mass. For the step from \(n\) to \(n+1\)
keep the initial segment with \(b_i\le 2^n\zeta\). It has unchanged
cumulative masses and satisfies the induction hypothesis. The other
atoms have total mass at most \(2^{n+1}\zeta\), and each minimum is
at most \(3\zeta/(2^n\zeta)\). They add at most \(6\zeta\).
This proof also works in reverse order.

Here \(8u=2^{3+6j}\zeta\), so each side costs at most
\((19+36j)\zeta\) per interval. With at most \(2w^2\) intervals
and band mass at most \(8u\), the contribution of the band is at most
\begin{align*}
 2w^2\cdot24(19+36j)\zeta+8u\cdot148/w^4
 &= (2096+1728j)2^{-j}s\\
 &\le(2200+1800j)2^{-j}s .
\end{align*}
Choose \(n\) large enough to include all nonempty bands \(j<n\).
Induction, or subtraction of consecutive tails, gives
\[
 \sum_{j=0}^{n-1}\frac{2200+1800j}{2^j}
 =8000-\frac{8000+3600n}{2^n}\le8000.
\]
The discarded mass contributes at most \(4s\). Averaging over the
windows and including the case \(M<1\) gives, for every \(0<x<1\)
and every profile \(\mu\) with \(F_L(x,\mu)=f(x)\),
\begin{equation}\label{sp:remainder}
 \spD_L(x,\mu)\le\frac{8192}{\sqrt{\lambda L x}} .
\end{equation}

\subsubsection{End of the argument}
Fix \(0\le x<y\le1\). By \eqref{sp:deriv}, continuity at the endpoints
and the mean value theorem, every fixed profile gives an increment
between zero and \(\lambda(y-x)\). Take minimizers \(\mu_x,\mu_y\)
of the local path at the two times. Then
\[
 0\le F_L(y,\mu_y)-F_L(x,\mu_y)
 \le f(y)-f(x)
 \le F_L(y,\mu_x)-F_L(x,\mu_x)\le\lambda(y-x).
\]
Thus \(f\) is continuous on the closed interval.

Choose \(\mu_1\) minimizing at \(x=1\) on the local path. By
\eqref{sp:ends} and monotonicity of the global curve at this one
profile,
\[
 \mathcal F_N=F_N(0,\mu_1)\le F_N(1,\mu_1)=F_L(1,\mu_1)=f(1),
 \qquad \mathcal F_L=f(0).
\]
Put \(K=4096\sqrt{\lambda/L}\). At any interior \(x\) choose a
profile \(\mu_x\) with \(F_L(x,\mu_x)=f(x)\). The same curve bounds
\(f\) from above at all other times. Thus \eqref{sp:deriv} and
\eqref{sp:remainder} imply
\[
 \liminf_{z\downarrow x}\frac{f(z)-f(x)}{z-x}
 \le \partial_x F_L(x,\mu_x)\le \frac{K}{2\sqrt{x}}.
\]
For \(0<a<1\) compare \(f\) on \([a,1]\) with
\(B(x)=f(a)+K\sqrt{x}\). We have \(f(a)\le B(a)\) and the displayed
right slope is bounded by \(B'(x)\) for \(a\le x<1\).
To see why this suffices, subtract \(B(x)+\varepsilon(x-a)\) from
\(f(x)\), where \(\varepsilon>0\). The resulting continuous function
has strictly negative lower right slope at every point short of
\(1\). Its minimum on \([a,1]\) must therefore occur at \(1\).
Comparison with its value at \(a\) and then
\(\varepsilon\downarrow0\) gives \(f(1)\le f(a)+K\).
Let \(a\downarrow0\) and use continuity. We obtain
\[
 \mathcal F_N-\mathcal F_L\le f(1)-f(0)\le4096\sqrt{\lambda/L}.
\]
Combining with the direct interpolation proves \eqref{sp:window}.
\finishproof{Lemma~\ref{sp:comparison}}

\subsection{Regularity of the recursion on the grid}\label{app:regularity}
This is a complement to the proof of Lemma~\ref{sp:comparison}: we justify the differentiations.

The terminal logarithmic sum has bounded
first and second directional derivatives in fixed disorder and field
directions. These derivatives are means and covariances of bounded
features. The first two recursions propagate finite uniform bounds at
each of the finitely many steps. On subtracting the incoming value
before exponentiating, a step with bounded first derivatives admits a
bound of the form \(e^{C|z|}\) on compact parameter intervals.
The normalizing integral is bounded below using \(e^{-C|z|}\).
Polynomial factors from derivatives of the Gaussian displacements
are integrable against the same type of bound. These estimates give
continuity up to both endpoints and justify differentiation locally
in the open time interval. No derivative at \(x=0,1\) is used.

\subsection{A window follows the system}
\beginproof{Lemma~\ref{sp:lockprop}}
\paragraph{Transfer from free-energy to overlap.}
For a symmetric nonnegative-entry matrix \(D\) with row sums one,
use the ordered-pair interaction
\[
 Y_D(\boldsymbol{\sigma})=\sum_{i,k}\sqrt{\lambda D_{ik}/2}\,g_{ik}\sigma_i\sigma_k,
 \quad \mathcal F_{\rm ker}(D)=\mathcal F(G+Y_D),\qquad Q(D)=\tau^\top D\tau/N .
\]
The diagonal terms are centered scalar Gaussians and have no effect
on the Gibbs measure or expected free-energy. The covariance of \(Y_D\)
is \(\lambda NQ(D)/2\). Thus \(\mathcal F_{\rm ker}(K_j)=\mathcal F_j\). Write \(\Es^D\)
for the joint expectation at \(G+Y_D\). For such a matrix \(D\)
satisfying \(0\preceq D\preceq K_j\), apply \eqref{sp:tangent}
to the ordered-pair variances from \(D\) to \(K_j\). The constant
terms cancel because the row sums agree. This gives
\[
 0\le \frac{\lambda}{4}\Es^D[Q_j-Q(D)]
 \le \mathcal F_{\rm ker}(D)-\mathcal F_j\le \mathcal F_N-\mathcal F_j .
\]
Indeed \(K_N={\bf 1}{\bf 1}^\top/N\preceq D\), by splitting off
the constant vector. Gaussian interpolation from \(D\) to \(K_N\)
has derivative \(\lambda\E\av{Q(D)-q^2}/4\ge0\) at its current
Gibbs law. This proves the last inequality. Consequently
\[
 \Es^D[Q_j-Q(D)]\le \frac{16384}{\sqrt{\lambda j}}.
\]
The choice of \(D\) matters because it fixes the law on the left.

\emph{The ring.} Take \(j<N\), \(m=\min(2j,N)\), \(D=K_m\)
and \(\lambda=\beta^2m^{1-\rho}\). When \(m=2j\), the average on a
window of length \(m\) is the mean of the averages on its two halves.
Squaring and averaging over origins, for an arbitrary real vector in
place of \(\tau\), gives \(K_m\preceq K_j\). When \(m=N<2j\)
the same order follows by averaging all windows.

Each entry of \(K_m\) is at most \(1/m\). For distinct sites with
positive entry their ring distance is at most \(m\). Thus
\(\lambda(K_m)_{ik}\le\beta^2d(i,k)^{-\rho}\).
In \(G\) keep the physical fields and give the pair \(i,k\) the
remaining variance \(\beta^2d(i,k)^{-\rho}-\lambda(K_m)_{ik}\).
This base is translation invariant. Adding the two orientations in
\(Y_D\) recovers the physical pair variance, so the transfer bounds
\(U_j-U_m\). Moreover \(\lambda j\ge \beta^2 2^{1-\rho}j^{2-\rho}\).

\emph{The hierarchy.} Write \(N=2^n\), \(j=2^k<N\), \(m=2j\) and
\[
 p=2^{1-\rho},\qquad
 b=\beta\sqrt{\frac{1-2^{-\rho}}{2^{\rho-1}-1}},\qquad
 w_a=b^2(1-p)p^a .
\]
The kernel \(K_{2^{a+1}}\) averages within blocks of size \(2^{a+1}\).
On a pair in the same such block the contribution of
\(w_a K_{2^{a+1}}\) is
\[
 \frac{w_a}{2^{a+1}}=\beta^2
       \big(2^{-\rho(a+1)}-2^{-\rho(a+2)}\big).
\]
Summing over the common blocks of two distinct sites gives precisely
\(\beta^2[d(i,k')^{-\rho}-(2N)^{-\rho}]\) for sites \(i,k'\).
Keep the fields and the terms with \(a<k\) in the base, combining
their off-diagonal pair variances. For the remaining levels take
\[
 \lambda=\sum_{a=k}^{n-1}w_a,\qquad
 D=\lambda^{-1}\sum_{a=k}^{n-1}w_a K_{2^{a+1}} .
\]
The base is invariant under the block symmetries required at scale
\(j\). The physical Gibbs law is recovered at \(D\). Each coarser
averaging kernel is dominated by the preceding one, by the two-halves
argument. Hence \(0\preceq D\preceq K_m\preceq K_j\), and
\[
 0\le U_j-U_m\le\Es^D[Q_j-Q(D)],\qquad
 \lambda j\ge w_k2^k=b^2(1-p)j^{2-\rho}.
\]

Put \(\kappa_\rho=(1-2^{-\rho})2^{1-\rho}\) and \(\gamma=1-\rho/2\).
The identity \(b^2(1-p)=\beta^2\kappa_\rho\) and the ring bound give,
with the respective \(\lambda\)'s,
\begin{equation}\label{eq:spatial}
 0\le U_j-U_m\le\frac{16384}{\sqrt{\lambda j}}
 \le\frac{16384}{\sqrt{\kappa_\rho}}\,Tj^{-\gamma}.
\end{equation}
Iterate until reaching \(N\). All starting lengths in this sum are
\(2^a j\), including the last start on a ring with a truncated step.
The sum is at most \(16384\,Tj^{-\gamma}/[\sqrt{\kappa_\rho}
(1-2^{-\gamma})]\). Apply \eqref{sp:identity}, then take \(j=1\)
and use \(Q_1=1\).
\finishproof{Lemma~\ref{sp:lockprop}}

\section{The probability of a mark: Lemma \ref{single:activation}}\label{app:mark}
\beginproof{Lemma~\ref{single:activation}}
To get a lower bound on \(\Es I_i\), strengthen just the bond of pair \(i=(l_i,r_i)\). Write \(v\) for the variance of the Gaussian multiplying \(S_i\) in the exponent and \(\mathcal F_{\rm bond}(v)\) for the expected log partition function with all other variances fixed. Since \(\mathcal F_{\rm bond}'(v)=(1-\E_v\av{S_i}^2)/2=\E_{*,v}I_i\), applying \eqref{sp:tangent} in both directions gives
\[
 (v'-v)\E_{*,v'} I_i\le \mathcal F_{\rm bond}(v')-\mathcal F_{\rm bond}(v)\le(v'-v)\E_{*,v} I_i
 \qquad(v'>v).
\]
For a lower bound we may therefore replace this bond by \(a_{\rm aux} g\) in the exponent, with \(a_{\rm aux}=b(1+F_*)\) and \(g\) standard normal, since \(v\le b^2\le a_{\rm aux}^2\). Equality requires no change.

Omit the entire bond and let \(Z_\pm^*\) be the sums in the two sectors \(S_i=\pm1\). The threshold \(z=(2a_{\rm aux})^{-1}\log(Z_-^*/Z_+^*)\) is independent of \(g\). Reversing the Gaussian row at \(l_i\), including its field, sends \(z\) to \(-z\) by flipping that spin. Reversing a single coordinate \(g_j\) with coefficient \(a_j\) changes \(z\) by at most \(2|a_jg_j|/a_{\rm aux}\), by bounding the change of each log sum. To combine these bounds, write \(z_A\) for the threshold after reversing coordinates in \(A\). For \(j\notin A\),
\[
 \E(z-z_{A\cup\{j\}})^2\le \E(z-z_A)^2+\E(z-z_{\{j\}})^2 .
\]
Indeed, twice the right side minus twice the left equals \(\E(z+z_{A\cup\{j\}}-z_A-z_{\{j\}})^2\) by sign invariance. Iterating over the row gives \(4\E z^2\le4\sum_j a_j^2/a_{\rm aux}^2\). Even counting the replacement bond, \(\E z^2\le(h^2+b^2+a_{\rm aux}^2)/a_{\rm aux}^2\le3\), so \(\Prob(|z|\le3)\ge1/2\).

On this event integrate over \(z\le g\le z+1/a_{\rm aux}\). The standard normal density \(\phi\) is at least \(\phi(4)\), and \eqref{de:mark} gives a conditional mark probability at least \(2/(2\exp(1))^2\), since \(0\le a_{\rm aux}(g-z)\le1\). Multiplying the probability of the event, the mass of this interval and the lower bound on the conditional probability gives \(c_*/a_{\rm aux}\). The tangent inequality transfers the estimate to the original bond. Sum over the pairs.
\finishproof{Lemma~\ref{single:activation}}

\section{Marks come in large groups: Lemma \ref{lem:groups}}\label{app:groups}
We show that marks rarely occur in small groups, with an error bounded by a negative power of the block size. The power can be small. What matters is that we choose it before specifying the field. We use the units \(b,h\) of Section~\ref{sec:units}. The proof has four parts: the choice of the parameters, a lower bound on \(\Es[n_1n_2]\), an upper bound, and the comparison of the two.

\beginproof{Lemma~\ref{lem:groups}}
\subsection{The induction and its parameters}\label{single:ind}
For \(x<1\), let \(\mathcal P(x)\) be the assertion of the lemma for this value of \(x\): there are \(p>0\) and \(k_0\) such that \eqref{single:power} holds for all dyadic \(k\ge k_0\), both models, every aligned block of \(k\) pairs, every \(b\ge k^4\) and every \(h\in\mathbb R\).

Write \(\alpha=\rho-1\), \(e=2-\rho=1-\alpha\) and \(\sigma=\rho/2\). The induction step is
\begin{equation}\label{single:step}
 \mathcal P(\theta)\quad\Longrightarrow\quad \mathcal P(x)
 \qquad\bigl(\theta<1,\quad 0<x<e+\alpha\theta\bigr).
\end{equation}
Fix the exponent \(p>0\) given by \(\mathcal P(\theta)\) and choose \(x<z<e+\alpha\theta<1\). Define, in this order,
\begin{equation}\label{single:choices}
 \begin{aligned}
 \omega&=(e+\alpha\theta-z)/2, &
 s&=\tfrac1{16}\min\{\omega,e,\alpha p\},&
 d_*&=\min\{1,s/16,(z-x)/16\},\\
 \Delta&=k^{z-1},&
 w_*&=k^s,&
 \eta&=k^{-d_*}.
 \end{aligned}
\end{equation}
All three exponents on the first line are strictly positive. We will prove \eqref{single:power} at \(x\) with the new exponent \(d_*\).

Here is the logic of the step. Suppose that too many marks belong to groups of size at most \(k^x\). We will compare two estimates of a single three-replica expectation. The lower bound comes from changing just two Gaussian variables. The upper bound comes from counting the possible groups of tiles on which the marks occur. After normalization the lower bound is at least a constant times \(w_*^{-3}\), whereas the upper bound is at most a constant times \(w_*^{-4}\). Equation~\eqref{single:contradiction} will give the contradiction.

The constants in the next two estimates depend on \(\rho\). We distinguish the lower bound \(a_\circ b\), \(a_\circ>0\), on the direct amplitudes used in the two-coordinate calculation from the common constant \(c>0\) in the upper estimate. In particular, for direct bonds \(a_\circ b\le a_i\le b\) and \(cb\le a_i\), and for all bonds inside the block \(a_e\ge cb k^{-\sigma}\). To see these bounds, recall that a direct pair has distance two on the tree and one on the ring. All distances in the block are at most \(2k\) and the finite-tree subtraction leaves at least \(1-2^{-\rho}\) times the leading variance. The upper bound follows from the normalized row sum.

\subsection{From one mark to two different minority replicas}\label{single:witness}

For three replicas, let \(n_r\) count the pairs where replica \(r\) is the
only one with its value of the spin product. In particular \(m=n_1+n_2\). The quantity we compare from both sides is
\[
 \mathcal A(D)=\Es[n_1n_2\ind_{\{m\le D\}}].
\]
Suppose that \(\Es[m\ind_{\{m\le k^x\}}]\ge\eta k/b\).
We will find many ordered pairs of coordinates at which changing two couplings
can produce different minority replicas while keeping \(m\) small.

\paragraph{One Gaussian coordinate.}
Write \(\boldsymbol S=(S_i)_{0\le i<k}\) for the vector of pair products, with \(S_i(\boldsymbol{\sigma})\in\{-1,1\}\), and \(a_i g_i S_i\)
for its direct term in the exponent, with \(a_\circ b\le a_i\le b\).
The \(g_i\) are independent standard normals with density \(\phi\).
Sum the Gibbs weights of all configurations with product vector \({\boldsymbol S}\), including
all exterior spins, to obtain \(Z({\boldsymbol S})\). The score
\[
 \mathcal M({\boldsymbol S})=b^{-1}\log Z({\boldsymbol S})=\mathcal M_{\rm ext}({\boldsymbol S})+\sum_i (a_i/b)g_iS_i
\]
has \(\mathcal M_{\rm ext}\) independent of the direct coordinates. Every label \({\boldsymbol S}\) occurs
because the pairs are disjoint. The scores are almost surely distinct, since
each difference between distinct labels has a nonzero Gaussian slope.

Recall the threshold \(\nu_i\) from \eqref{de:mark}. Given a mark, the replicas are drawn from opposite sectors in a uniformly random order. Conditional on the order, these draws are independent. Neither sector law depends on \(g_i\).

Set \(r_0=\sqrt{4d_*\log k}\). For \(0\le R\le\min(|u|,a)\), \(a>0\),
\begin{equation}\label{single:tail}
 \int_{\mathbb R}\tfrac12\sech^2(a(t-u))\,\phi(t)\,\dd t
 \le \frac{4\phi(0)}{a}\exp(-R^2/2).
\end{equation}
Indeed, \(R\le |t|+|t-u|\) and \(R\le a\) imply
\(t^2/2+a|t-u|\ge R^2/2\) by completing the square.
Use \(\tfrac12\sech^2 v\le 2e^{-2|v|}\) and integrate \(e^{-a|t-u|}\).
Thus the contribution of a distant center still contains a factor \(b^{-1}\).

In either sector a draw misses a most probable label with probability
at most the probability that two independent sector draws differ.
Indeed \(\sum_{\boldsymbol S} \pi({\boldsymbol S})^2\le\max_{\boldsymbol S}\pi({\boldsymbol S})\) for their label law \(\pi\).
Bound disagreement by summing over coordinates \(j\). Gaussian integration
by parts within the sector gives
\[
 \E\frac{1-\av{S_j}_{\rm sec}^2}{2}
 =\frac{\E[g_j\av{S_j}_{\rm sec}]}{2a_j}
 \le\frac{\E|g_j|}{2a_\circ b}.
\]
Let \(E_i\) be the event that \(|\nu_i|\le r_0\) and opposite sector modes
exist at Hamming distance at most \(k^x\). Write
\(A=4\phi(0)/a_\circ+\E|g_0|/(2a_\circ)+1\).
On \(|\nu_i|\le r_0\), a marked draw with \(m\le k^x\) requires \(E_i\)
or a missed mode. Use \eqref{single:tail} with \(R=0\) here and \(R=r_0\)
elsewhere, since \(r_0\le a_\circ b\) for large \(k\). Integrating first in \(g_i\) yields
\[
 \Es[I_i\ind_{\{m\le k^x\}}]
 \le (A/b)\bigl(\Prob(E_i)+e^{-r_0^2/2}+2kA/b\bigr).
\]
Both \(Ae^{-r_0^2/2}=Ak^{-2d_*}\) and \(2kA^2/b\) are at most \(\eta/4\)
for large \(k\). Thus \(\sum_i\Prob(E_i)\ge\eta k/(2A)\).

\paragraph{A common set of variable coordinates.}
Call \(i\) active if \(E_i\) holds and \(|g_i-\nu_i|\le\Delta/4\).
Let \(X\) count the active indices. Since \(E_i\) is independent of \(g_i\),
integrating this interval gives
\begin{equation}\label{single:active}
 \E X\ge m_0:=\mu k\Delta,\qquad
 \mu=\frac{\phi(r_0+4)\eta}{8A}.
\end{equation}
Here the interval has probability at least \(\phi(r_0+4)\Delta/4\)
on \(E_i\). For any fixed \(t>0\),
\(\phi(r_0+t)\ge\phi(0)e^{-t^2}k^{-4d_*}\) by
\((r_0+t)^2/2\le r_0^2+t^2\). Hence \(\mu\ge C_1 k^{-5d_*}\)
with \(C_1>0\). As \(k\Delta=k^z\) and \(5d_*<z-x\),
\(1+2\lfloor k^x\rfloor\le m_0/4\) eventually.

Let \({\boldsymbol S}^\star\) maximize \(\mathcal M\), and for active \(i\) let \({\boldsymbol S}^{(i)}\) maximize
\(\mathcal M\) with the opposite sign at \(i\). These two sector modes differ in at most
\(\lfloor k^x\rfloor\) places. The two log partition sums in these sectors divided by \(b\)
differ by at most \(2(a_i/b)|g_i-\nu_i|\le\Delta/2\).
Each exceeds its sector maximum by between zero and \(k\log 2/b\le\Delta/2\).
Thus \(\mathcal M({\boldsymbol S}^{(i)})\ge \mathcal M({\boldsymbol S}^\star)-\Delta\).

Let \(\mathcal S\) consist of coordinates that can change from \({\boldsymbol S}^\star\) among labels
within \(5\Delta\) of the maximum. Define \(\mathcal S_i^\pm\) similarly within
each sector at \(i\), relative to its own maximum. For active \(i\),
\(|\mathcal S|\le k\Delta+|\mathcal S_i^+|+|\mathcal S_i^-|\), since a label within \(5\Delta\) of the
global maximum is within \(5\Delta\) of its own sector maximum, which differs
from \({\boldsymbol S}^\star\) on at most \(k^x\le k\Delta\) coordinates. Both sector sets are independent of \(g_i\).
A free coordinate \(j\) can vary only if the two maxima with opposite signs at
\(j\) differ by at most \(5\Delta\). Their difference has slope \(2a_j/b\)
in \(g_j\), giving probability at most \(5\phi(0)\Delta/a_\circ\).
Integrating the active interval first, of probability at most \(\phi(0)\Delta/2\), gives
\[
 \begin{aligned}
 X|\mathcal S|&\le Y:=\sum_{i\ {\rm active}}(k\Delta+|\mathcal S_i^+|+|\mathcal S_i^-|),\\
 \E Y&\le C_{\rm br}(k\Delta)^2,\qquad
 C_{\rm br}=\tfrac12\phi(0)(1+10\phi(0)/a_\circ).
 \end{aligned}
\]

\paragraph{Counting ordered witnesses.}
Put \(B_{\rm cut}=2C_{\rm br}/\mu\) and \(D=B_{\rm cut}k\Delta\).
A witness at \(i\ne j\) requires \(|g_i|,|g_j|\le r_0+1\).
Orient the two signs so a global maximizing label lies in sector \(00\),
and write \(\mathcal M_{rs}\) for the maximum in sector \(rs\), where a bit \(1\)
reverses that sign. We require \(\mathcal M_{10},\mathcal M_{01}\ge \mathcal M_{00}-\Delta\)
and \(|\mathcal S|\le D\). Every active coordinate has \(|g_i|\le r_0+\Delta/4\).
Existence of such a choice is measurable by finite
comparisons. Let \(U\) count the ordered witnesses.

Keep all active indices if \(|\mathcal S|\le D\), and none otherwise. Their
number \(J_0\) satisfies \(D(X-J_0)\le Y\). An ordered pair of distinct
kept indices is a witness unless \({\boldsymbol S}^{(i)}\) changes \(j\) or \({\boldsymbol S}^{(j)}\) changes
\(i\), since otherwise these labels realize the two adjacent maxima.
For each kept index there are at most \(\lfloor k^x\rfloor\) such
changes in its own list. Summing the list sizes and then counting both orders bounds the number of excluded ordered pairs by twice that sum. Thus \(J_0^2\le U+(1+2\lfloor k^x\rfloor)J_0\).
Using \((2J_0-m_0)^2\ge0\) and the separation after \eqref{single:active},
\[
 3m_0(DX-Y)\le 3m_0DJ_0\le 4DU+Dm_0^2 .
\]
Integrating, with \(\E Y\le Dm_0/2\), gives \(\E U\ge m_0^2/8\).

\paragraph{Tuning two sector free-energies.}
Freeze everything except \(g_i,g_j\). Write \(P_{ij}\) for the conditional
witness probability. If positive, choose any witnessing point
\((g_i^0,g_j^0)\) and its orientation. Denote the pair products of the chosen maximizing label by \(S_i^\star,S_j^\star\). Use the independent coordinates
\[
 X_i=2(a_i/b)S_i^\star(g_i^0-g_i),\qquad X_j=2(a_j/b)S_j^\star(g_j^0-g_j).
\]
Up to a common additive term, every score in sector \(rs\) shifts by
\(rX_i+sX_j\). At any other witness one of the four sectors wins and
its two neighbors are within \(\Delta\) of it in maximum score.
For each winning sector these two comparisons constrain \(X_i,X_j\)
separately to intervals of radius \(\Delta\). The absolute slopes are
in \([2a_\circ,2]\), so \(P_{ij}\le 4(C_2\Delta)^2\), where \(C_2=2\phi(0)/(2a_\circ)\).

At the chosen point define the sector free-energies in units rescaled by \(b\) as \(F_{rs}=b^{-1}\log\sum_{{\boldsymbol S}\in rs}e^{b\mathcal M({\boldsymbol S})}\).
For large \(k\), \(b\Delta\ge k^{3+z}\ge(k+1)\log 2\), so \(2\cdot 2^k e^{-b\Delta}\le1\). Hence
\(\mathcal M_{rs}\le F_{rs}\le \mathcal M_{rs}+\Delta\), and labels within \(\Delta\)
of \(\mathcal M_{rs}\) carry at least half the sector mass. This fraction is
unchanged by the shifts. Write \(u=F_{10}-F_{00}\), \(v=F_{01}-F_{00}\),
\(\kappa_{\rm sec}=F_{11}-F_{00}-u-v\). After shifting, the four relative free-energies
are \(0,u',v',u'+v'+\kappa_{\rm sec}\), with \(u'=u+X_i,\ v'=v+X_j\).
Choose the following target and sectors for replicas \(1,2,3\).
\[
\begin{array}{c|c|c}
 & (u',v') & \text{sectors in replica order}\\ \hline
 \kappa_{\rm sec}\le0 &(0,0)&(10,01,00)\\
 \kappa_{\rm sec}>0 &(0,-\kappa_{\rm sec})&(00,11,10)
\end{array}
\]
The required shifts are at most \(3\Delta\) in absolute value.
Indeed \(|u|,|v|\le2\Delta\), and for \(\kappa_{\rm sec}>0\),
\(v<v+\kappa_{\rm sec}=F_{11}-F_{10}\le2\Delta\).
In this case \(F_{11}>F_{10}+F_{01}-F_{00}\ge \mathcal M_{00}-3\Delta\), so \(\mathcal M_{11}\ge \mathcal M_{00}-4\Delta\).
Thus in either row every label within \(\Delta\) of a listed sector
maximum was within \(5\Delta\) of \(\mathcal M_{00}\) at the witness.
Any two such labels differ only on \(\mathcal S\).

At the target the three listed sectors tie for first. Throughout the
square of radius \(b^{-1}\) about it each trails the largest free-energy by at
most \(2/b\), since each difference has slopes of absolute value at most one.
Each prescribed sector therefore has probability at least \(1/(4\exp(2))\).
Keeping its labels within \(\Delta\) of the sector maximum leaves at least
\(\gamma_*=1/(8\exp(2))\). Independence of the replicas gives probability
at least \(\gamma_*^3\) for the three required draws.
These draws give minority replicas \(1,2\) at \(i,j\) in some order and
\(m\le D\). Each coordinate interval of the square has Gaussian probability
at least \(\ell_*/b\), where \(\ell_*=\phi(r_0+1+4/(2a_\circ))\).
Indeed its preimage has length at least \(1/b\) and lies within
\(4/(2a_\circ)\) of the witnessing coordinate.

Consequently the conditional probability of these two minority types
and \(m\le D\), multiplied by \(\Delta^2\), is at least
\(\tau b^{-2} P_{ij}\), with \(\tau=\ell_*^2\gamma_*^3/(4C_2^2)\).
This also holds for \(P_{ij}=0\). Only the two conditional probabilities
are integrated, so a measurable choice of witness is unnecessary.
Summing over ordered pairs counts \(2n_1n_2\) on the truncated event. Hence
\begin{equation}\label{single:transfer}
 \Delta^2\,2\mathcal A(B_{\rm cut}k\Delta)
 \ \ge\ \tau b^{-2}\E U
 \ \ge\ \tau b^{-2}\frac{(\mu k\Delta)^2}{8}.
\end{equation}
The same density estimate as in \eqref{single:active} gives
\(\tau\ge C_3 k^{-8d_*}\) for \(C_3>0\). Since \(8d_*<s\),
eventually \(0<B_{\rm cut}\le w_*\) and \(\mu,\tau\ge w_*^{-1}\).

\subsection{An upper bound by selecting whole tiles}\label{single:selected}

We next bound \(2\mathcal A(D)=2\Es[n_1n_2\ind_{\{m\le D\}}]\) with
\(D=B_{\rm cut}k\Delta\), \(\Delta=k^{z-1}\). The factor two accounts for both orders
of the two marked pairs. Divide the \(k=2^j=J\ell\) pairs into \(J\)
consecutive tiles of \(\ell\) pairs each. Write \(m_{ab,U}\) for the
number of marks between replicas \(a,b\) on tile \(U\), so
\(m=m_{12}=n_1+n_2\) and \(m_{13}=n_1+n_3\). The induction hypothesis
on each tile gives
\[
 F_{ab}=\sum_U m_{ab,U}\ind_{\{m_{ab,U}\le \ell^\theta\}},
 \qquad \Es F_{ab}\le\eps k/b,\qquad \eps=\ell^{-p}.
\]
Fix \(0<t<\ell^\theta\) and an integer \(M\ge0\) with \(D\le Mt\).
When \(m\le D\), let \(P\) consist of \emph{all} pairs in tiles with
\(m_{12,U}\ge t\). Otherwise set \(P=\varnothing\).
At most \(M\) tiles are selected. Listing their indices in order and
padding with blanks gives a deterministic family \(\mathcal L\) of
possible unions with \(1\le|\mathcal L|\le(J+1)^M\).

\paragraph{The cost of discarded pairs.}
Write \(a_eG_e\) for the Gaussian bond in the Gibbs exponent, with
\(G_e\) standard normal, so \(G_i=g_i\) on direct bonds. On direct bonds \(i=(l_i,r_i)\) we have
\(a_i\ge bc\), and on all bonds inside the block \(a_e\ge w=bc\,k^{-\rho/2}\).
Set \(S_i^a=\sigma^a_{l_i}\sigma^a_{r_i}\), \(I_i=\ind_{\{S_i^1\ne S_i^2\}}\)
and \(\gamma=\E|G_i|\). Gaussian integration by parts on a direct bond gives
\[
 2a_i\Es I_i=\E[G_i\av{S_i}]\le\gamma .
\]
Indeed, the derivative of \(\av{S_i}\) in \(G_i\) is \(a_i(1-\av{S_i}^2)\).
This calculation holds conditionally on the other coordinates, so it remains valid after multiplication by any nonnegative integrable function of those coordinates. In particular \(\Es m\le\gamma k/(2bc)\).

For a spin test \(0\le F(\boldsymbol{\sigma}^1,\boldsymbol{\sigma}^2)\le m\), integration by parts
in \(G_j\) gives
\[
 4a_j\Es[F\ind_{\{j\text{ has minority }3\}}]
 =\Es[G_j S_j^1 F(1-I_j)] .
\]
Indeed, differentiation of the two Gibbs factors inserts
\(a_j(S_j^1+S_j^2-2S_j^3)\). In Cauchy-Schwarz, separate a factor
\(\sqrt F\) and use \(F(1-I_j)G_j^2\le\sum_{i\ne j} I_iG_j^2\).
Each summand has expectation at most \(\gamma/(2bc)\) by the preceding
integration in \(G_i\). Summing over \(j\) gives
\[
 (\Es[F n_3])^2\le \frac{\gamma}{32c^3}(k/b)^3\Es F .
\]
On a discarded tile when \(m\le D\), the type 1 count is less than
\(t\). If \(m_{13,U}\le \ell^\theta\) charge it to \(F_{13}\).
Otherwise the type 3 count exceeds \(\ell^\theta-t\), so the type 1 count
is at most \(r=t/(\ell^\theta-t)\) times the type 3 count.
The lost products from this endpoint are bounded by
\(n_2(F_{13}+r m_{13})\). Here replica 2 plays the role of the third
replica in the preceding inequality. Exchanging 1 and 2 for the other
endpoint gives, with counts restricted to \(P\) denoted by \(n_{a,P}\),
\[
 0\le\mathcal A(D)-\Es[n_{1,P}n_{2,P}]
 \le 2(k/b)^2\left(\sqrt{\frac{\gamma\eps}{32c^3}}
                  +\frac{\gamma r}{8c^2}\right).
\]

\paragraph{Turning retained products into a Gaussian sum.}
Give the left and right sites of each pair signs \(\epsilon_{l_i}=1\),
\(\epsilon_{r_i}=-1\). Put \(x_i=\tfrac12\sum_{u\in i}\epsilon_u\sigma^1_u\sigma^2_u\)
and define \(y_i\) by replacing replica 2 with 3. Then \(x_i^2=I_i\).
For \(i<j\) put
\[
 Y_{ij}=\sum_{u\in i,\,v\in j}
 \frac{\epsilon_u\epsilon_v G_{uv}\sigma^1_u\sigma^1_v}{4a_{uv}},
 \qquad R_P^{\rm cross}=2\sum_{i<j,\ i,j\in P}x_ix_jY_{ij}.
\]
With \(F=\ind_{\{i,j\in P\}}\), integration by parts in the four bonds
gives \(\Es[F x_ix_jY_{ij}]=\Es[F x_ix_j(x_ix_j-2y_iy_j)]\).
On \(I_iI_j=1\), exchange of replicas 1 and 2 preserves \(F,x_i,x_j\)
and replaces each \(y_a^2\) by \(1-y_a^2\), \(a=i,j\).
Expanding the square therefore gives the same expectation as
\(\Es[F I_i I_j(x_i y_j-x_j y_i)^2]\).
The square equals one when the two minority types are 1 and 2 in
either order. Consequently \(2\Es[n_{1,P}n_{2,P}]\le\Es R_P^{\rm cross}\).

\paragraph{Translating the Gaussian variables at fixed spins.}
First fix a candidate \(P\in\mathcal L\), with site set \(A\) inside
the block \(B\) of \(2k\) sites. Let \(s,s'\) be the first two
replicas, \(m_P=\sum_{i\in P}I_i\), and choose \(\lambda>0\), \(0<v\le 2k\lambda\). For sites
\(u\in i,{u'}\in j\) with \(i<j\) in \(P\), set
\[
 V_{u{u'}}=\frac{v x_i x_j\epsilon_u\epsilon_{u'} s_u s_{u'}}
                       {2m_P a_{u{u'}}},\qquad
 (U_s)_{u{u'}}=\frac{2\lambda}{a_{u{u'}}}
       (\ind_A(u)+\ind_A({u'}))s_us_{u'} .
\]
The first shift vanishes elsewhere and if \(m_P=0\). The second
formula applies to \emph{all} bonds in \(B\), and is zero outside.
Each row sum of \(|a_e V_e|\) is at most \(v\), since at most \(2m_P\)
sites contribute. Counting the nonzero terms gives
\[
 m_P G\cdot V=vR_P^{\rm cross},\qquad
 \|V\|^2\le X=(v/w)^2,\qquad
 \|U_s\|^2\le Z=4(2\lambda/w)^2 M(2\ell)(2k).
\]

Let \(\pi_G,\tilde \pi_G\) be the Gibbs laws on any two fixed nonempty
spin sectors. For each pair of labels \(\omega=(s,s')\), set
\(G_\omega=y+V_\omega\) at a common \(y\). For any \(\omega'\),
\(\pi_{G_\omega}(s)\le \pi_{G_{\omega'}+U_s}(s)\).
Indeed, against a competitor \(s''\) put
\(\chi_{u{u'}}=1-s_us_{u'} s''_u s''_{u'}\).
The change of log odds due to \(V_\omega-V_{\omega'}\) is at most
\(\sum_e |a_e(V_\omega-V_{\omega'})_e|\chi_e\).
Average \(\chi_{u{u'}}\le\chi_{ua}+\chi_{{u'} a}\) over \(a\in B\).
The row bound \(2v\le 4k\lambda\) yields at most
\(2\lambda\sum_{u\in A,\,a\in B}\chi_{ua}\), exactly the gain from \(U_s\).
Sum the competing weight ratios. The same argument applies to \(s'\).

\paragraph{Summing the translated probabilities.}
Define \(\mathcal C(G,U)=G\cdot U+\|U\|^2/2\) and
\(Z_\pi(G)=\sum_s \pi_{G+U_s}(s)e^{-\mathcal C(G,U_s)}\).
Gaussian translation gives \(\E Z_\pi=1\), and likewise for \(\tilde \pi\).
Choose \(\omega_0\) minimizing \(Z_\pi Z_{\tilde \pi}\) over the
\(G_\omega\). Replacing \(G_\omega\) by \(G_{\omega_0}\) in the two
linear costs changes their sum by at most
\(4\sqrt{XZ}\le D_0=2X+2Z\). The comparison just proved, using this
same minimizer for every numerator, gives
\[
 \sum_{\omega=(s,s')}
 \frac{\pi_{G_\omega}(s)\tilde \pi_{G_\omega}(s')
 e^{-\mathcal C(G_\omega,U_s)-\mathcal C(G_\omega,U_{s'})-D_0}}
 {Z_\pi(G_\omega)Z_{\tilde \pi}(G_\omega)}\le1 .
\]
Indeed, with the denominator replaced by its minimum the numerators
sum to at most that minimum. Integrate over standard Gaussian \(y\),
substituting \(y=G-V_\omega\) term by term. This inserts the factor
\(e^{-\mathcal C(G,-V_\omega)}\). Under the joint law of \(G\) and the two
sector draws, the resulting exponential divided by \(Z_\pi Z_{\tilde \pi}\)
has mean at most one. Take the geometric mean of this ratio,
\(Z_\pi\) and \(Z_{\tilde \pi}\), and bound it by the arithmetic mean.
Using the squared norm bounds gives
\[
 \E_{\rm sectors}e^{Y_P/3}\le1,\qquad
 Y_P=G\cdot V-H_P-\tfrac52 X-3Z,\qquad H_P=G\cdot(U_s+U_{s'}).
\]
On a mark at \(i\), condition on the two opposite product sectors.
Their laws omit \(G_i\), \(V_i=0\), and the direct terms in \(H_P\)
cancel. Integrating the mark probability first, averaging the two
orders and summing over \(i\) gives
\(\Es[m e^{Y_P/3}]\le\gamma k/(2bc)\) for every fixed candidate.

\paragraph{Bounding the cost of the selected tiles.}
Fix nonnegative bond weights \(D_e\) and define
\[
 X_D=\sum_{e=\{u,{u'}\}}D_eG_e s_u s_{u'} .
\]
Conditionally on \(s\), the negative log density of all the Gaussian variables, including the fields, has Hessian
at least the identity by convexity of the log partition function.
By \eqref{sp:BL} the conditional variance is at most \(\sum_e D_e^2\).
Sitewise sign changes of the spins, bonds and fields leave \(X_D\)
invariant and make its conditional mean independent of \(s\).
Integration by parts gives mean \(\sum_e D_ea_e\Es(1-\tau_u\tau_{u'})\),
where \(\tau_u=\sigma_u^1\sigma_u^2\).
The one-site window estimate \(\Es(\tau_u-q)^2\le C/b\) bounds
\(\Es(1-\tau_u\tau_{u'})\) by \(2C/b\), using the two squared errors.

For each tile \(U\), take \(G\cdot U_s\) with \(A\) equal to that tile and
delete the term on direct edge \(i\), obtaining \(h_{i,U}(s)\).
Here \(\sum_e D_ea_e\le4\lambda(2\ell)(2k)\). Thus
\[
 \Es h_{i,U}^2\le Q=4(2\lambda/w)^2(2\ell)(2k)
                    +\big[(2C/b)\,4\lambda(2\ell)(2k)\big]^2 .
\]
On a mark at \(i\) the deleted terms cancel between replicas.
By additivity over tiles and Cauchy-Schwarz, either replica's
remaining sum is at most \(X_i(s)=(M\sum_U h_{i,U}(s)^2)^{1/2}\).
At fixed \(s\) this omits \(G_i\), so integration by parts gives
\(2a_i\Es[I_i X_i(s)]=\Es[G_i S_i^1 X_i(s)]\le\sqrt{MJQ}\).
Summing these nonnegative bounds over all marks and both replicas
yields \(\Es[m_P H_P]\le k\sqrt{MJQ}/(bc)\) even for the random selection.

\paragraph{The normalized inequality.}
The exponential estimate was proved for each deterministic candidate. The selected set \(P\) depends on the replicas, so we must pay for that choice. For the actual \(P\), use \(x\le e^x\) at \(x=Y_P/3-\log|\mathcal L|\)
to obtain
\(Y_P\le3\log|\mathcal L|+3|\mathcal L|^{-1}\sum_{P'\in\mathcal L} e^{Y_{P'}/3}\).
Multiply by \(m_P\), replacing it by \(m\) only on the nonnegative
right side. The preceding bounds give
\[
 2v\Es[n_{1,P}n_{2,P}]\le \frac{k\sqrt{MJQ}}{bc}
 +\frac{\gamma k}{2bc}\left(\tfrac52 X+3Z+3M\log(J+1)+3\right).
\]
For \(k^{\rho-1}\le2\ell\), take any \(\xi>0\) and set
\(\lambda=\xi b/(\ell k)\), \(v=2k\lambda\). Then \(w^{-2}\le2\ell k/(bc)^2\), so
\(X\le8\xi^2J/c^2\), \(Z\le128\xi^2M/c^2\) and
\(Q\le\xi^2[128/c^2+(32C)^2]\).
Divide by \(v(k/b)^2\) and restore the discarded pairs.
Writing \(g=M/J,\ f=M\log(J+1)/J,\ u=1/J\), we obtain
\begin{equation}\label{single:upper}
 \begin{aligned}
 \frac{2\mathcal A(D)}{(k/b)^2}
 &\le \mathcal U
 =4\left(\sqrt{\frac{\gamma\eps}{32c^3}}+\frac{\gamma r}{8c^2}\right)
   +\frac{\sqrt{g[128/c^2+(32C)^2]}}{2c}\\
 &\quad+\frac{\gamma}{4c\xi}
 \left(\frac{20\xi^2}{c^2}+\frac{384\xi^2}{c^2}g+3f+3u\right).
 \end{aligned}
\end{equation}

\subsection{The two estimates are incompatible}\label{single:close}
We now specify the tiles and the cutoff \(t\) used in the upper bound. Let
\begin{equation}\label{single:tiles}
 \ell=2^{\lfloor\alpha\log_2 k\rfloor},\qquad
 J=k/\ell,\qquad
 t=\ell^\theta k^{-\omega},\qquad M=\left\lceil B_{\rm cut}J k^{-\omega}\right\rceil .
\end{equation}
The child blocks are aligned because \(\ell\) divides \(k\). Also \(\ell\to\infty\), \(b\ge k^4\ge \ell^4\), and \(k^\alpha/2\le \ell\le k^\alpha\), so the child estimate and the geometric requirements of the upper bound apply. Since \(\theta<1\),
\[
 J \ell^\theta=k \ell^{\theta-1}\ge k^{e+\alpha\theta},\qquad
 Mt\ge B_{\rm cut}J\ell^\theta k^{-2\omega}\ge B_{\rm cut}k^z=B_{\rm cut} k\Delta .
\]
Thus the same cutoff \(D\) occurs on both sides.

For large \(k\), all five errors \(\eps,r,g,f,u\) in \eqref{single:upper} are at most \(w_*^{-8}\). Indeed \(w_*^{12}\le k^\omega\), \(w_*^{12}\le k^e\le J\), and \(2^p\le k^{\alpha p-8s}\) eventually. Hence
\[
 \eps\le2^p k^{-\alpha p}\le w_*^{-8},\qquad
 r=\frac1{k^\omega-1}\le w_*^{-8},\qquad
 g\le B_{\rm cut} k^{-\omega}+J^{-1}\le w_*^{-9}.
\]
Moreover \(f=g\log(J+1)\le g w_*\) since \(\log(2k)\le k^s\) eventually, and \(u=J^{-1}\le w_*^{-12}\).

Choose \(\xi=w_*^{-4}\), so all five errors are at most \(\xi^2\). Denote by \(U_0\) the right side of \eqref{single:upper} with all five errors and \(\xi\) replaced by one. Term by term, \(\mathcal U\le U_0\xi\). For example \(g\le\xi^2\) bounds the square-root term by its coefficient times \(\xi\), while \(f/\xi,u/\xi\le\xi\). But \eqref{single:transfer} and \eqref{single:upper} together imply
\begin{equation}\label{single:contradiction}
 \frac1{8w_*^3}
 \ \le\ \frac{\tau\mu^2}{8}
 \ \le\ \frac{2\mathcal A(B_{\rm cut}k\Delta)}{(k/b)^2}
 \ \le\ \mathcal U
 \ \le\ \frac{U_0}{w_*^4}.
\end{equation}
The inequality is impossible once \(w_*>8U_0\). This proves \eqref{single:step}.

\paragraph{Reaching every exponent below one.}
For \(\theta_0=-(2-\rho)/4<0\), \(\mathcal P(\theta_0)\) holds with \(p=1\) because \(m\) is integer and \(k^{\theta_0}<1\) for \(k>1\). Take \(x_j=1-\sigma^j\) for \(j\ge1\). We have \(x_1=e/2<e+\alpha\theta_0\) and
\[
 e+\alpha x_j-x_{j+1}=(1-\sigma)\sigma^j>0 .
\]
Induction gives \(\mathcal P(x_j)\) for every \(j\). Since \(x_j\uparrow1\) and decreasing the cutoff can only decrease the truncated expectation, \(\mathcal P(x)\) holds for every \(x<1\). This is Lemma~\ref{lem:groups}.
\finishproof{Lemma~\ref{lem:groups}}

\section{Thermal against total variance: Lemma \ref{lem:thermal}}\label{app:thermal}
\beginproof{Lemma~\ref{lem:thermal}}
Write the exponent of \eqref{eq:gibbs} as \(g\cdot X(\boldsymbol{\sigma})\), where the coordinates of \(g\) are independent standard normals. Thus the entries of \(X\) are spins and spin products multiplied by their amplitudes. Take two independent draws \(S,U\) at fixed disorder. We prove \eqref{eq:BLpair}.

Write \(f_s(g)=\av{F(s,U)}_g\). Given \(S=s\), Bayes' formula gives the potential of \(g\) and its Hessian,
\[
 V_s(g)=\tfrac12\|g\|^2+\log Z(g)-g\cdot X(s)+\mathrm{const},
 \qquad D=\nabla^2 V_s=I+\Cov_g(X).
\]
Here \(\Cov_g\) denotes covariance under the Gibbs law at fixed \(g\).
Differentiation gives \(\nabla f_s=\Cov_g(X,F(s,U))\).
For a vector \(v\), expand the nonnegative expression
\[
 |v|^2+\Var_g\!\left(F(s,U)-v\cdot X(U)\right)
 =\Var_g F(s,U)-2v\cdot\nabla f_s+v^\top Dv.
\]
Putting \(v=D^{-1}\nabla f_s\) bounds \(\nabla f_s^\top D^{-1}\nabla f_s\) by \(\Var_g F(s,U)\).

Multiplication of spin \(i\) by \(s_i\), the Gaussian on \(ij\) by \(s_i s_j\) and the site Gaussian by \(s_i\) sends \(s\) to the all-plus configuration. This change preserves the Gaussian law and \(F\). Thus \(\E[f_S(g)\mid S]\) is constant. By \eqref{sp:BL} conditional on \(S\),
\[
 \Var_* f_S(g)\le A,\qquad A=\E_{g,S}\Var_{U\mid g} F(S,U).
\]
Total variance first at fixed \((g,S)\), then at fixed \(g\), gives
\(\Var_*F=A+\Var_*f_S\le2A\le2\E\Var_{\rm th}F\).
\finishproof{Lemma~\ref{lem:thermal}}

\section{Lemmas for Theorem \ref{thm:high}}\label{app:high}
\beginproof{Lemma~\ref{lem:sus}}
Define \(m=\av{\boldsymbol{\sigma}}\), \(C_{ij}=\av{\sigma_i\sigma_j}-m_i m_j\) and
\(\chi_N=N^{-1}\E\tr C^2\).
For one Gibbs draw \(S\) put
\[
 M=\frac{|m|^2}{N}=\av q,\qquad Z_S=\frac{S\cdot m}{N},
 \qquad Y=Z_S-M/2.
\]
Conditional on \(S=s\), the Gaussian disorder again has Hessian \(D=I+\Cov_g(X)\) in its potential. The gauge transformation used in the proof of Lemma~\ref{lem:thermal} preserves \(Y\), since it changes the signs of \(S_i\) and \(m_i\) together. The conditional mean of \(Y\) is therefore constant in \(s\).
Differentiating each \(m_i\) gives
\[
 \nabla_g Y=\Cov_g(X,L_s),\qquad
 L_s(U)=N^{-1}(s-m)\cdot U .
\]
In this covariance the coefficient \(s-m\) is evaluated at the current \(g\). Apply the quadratic inequality in the proof of Lemma~\ref{lem:thermal} to this linear observable at that \(g\). Then \eqref{sp:BL} gives
\[
 \Var_*Y\le\E_{g,S}\Var_{U\mid g}L_S(U)
 =N^{-2}\Es[(S-m)^\top C(S-m)]
 =N^{-2}\E\tr C^2=\chi_N/N.
\]
For the converse comparison put \(B_g=\av{(Z_S-M)^2}=m^\top C m/N^2\). Expanding the conditional moments, using independence of the two replicas and \(\av{\sigma_i\sigma_j}=C_{ij}+m_i m_j\), gives
\[
 \av{(Y-\bar{q}_N/2)^2}=B_g+\tfrac14(M-\bar{q}_N)^2,\qquad
 \av{(q-\bar{q}_N)^2}=N^{-2}\tr C^2+2B_g+(M-\bar{q}_N)^2 .
\]
As \(B_g\ge0\), averaging yields \(V_N\le\chi_N/N+4\Var_*Y\le5\chi_N/N\).
\finishproof{Lemma~\ref{lem:sus}}
\beginproof{Lemma~\ref{lem:pin}}
Let \(b_{ij}=\beta\sqrt{v_{\{i,j\}}}\) for \(i\ne j\), with \(b_{ji}=b_{ij}\), and suppose \(\sum_{j\ne i} b_{ij}^2\le D\) for every \(i\). We keep the entire Gaussian array and fix an arbitrary subset of spins to prescribed values. All covariances below refer to this pinned system. A fixed spin has a zero covariance row.

Take a free site \(i\). Let \(Z_\pm\) be the two partition sums with spin \(i\) fixed to \(\pm1\), omitting its own field. Write \(m_j^\pm,C_{jk}^\pm\) for the corresponding means and covariances. Set
\[
 d_i=\tfrac12\log(Z_+/Z_-),\quad
 \Delta_{ij}=\tfrac12(m_j^+-m_j^-).
\]
The two possible values of spin \(i\) have weights proportional to \(\exp(\pm h z_i)Z_\pm\).
Conditioning on that spin gives
\[
 C_{ij}=(1-m_i^2)\Delta_{ij},\qquad
 \Delta_{ii}=1,\qquad 1-m_i^2=\sech^2(hz_i+d_i).
\]
Both \(d_i\) and \(\Delta_{ij}\) are independent of \(z_i\).

We first bound the cost of the diagonal factor. Write \(k(x)=\sech^4 x\). For \(h>0\), let \(p\) be the density of \(h z\) with \(z\) standard normal. For every shift \(u\),
\[
 [p(x)-p(x+u)][k(x)-k(x+u)]\ge0
\]
because both functions decrease with absolute value. By evenness, this inequality compares the sums of the unshifted and shifted integrands at \(x\) and \(-u-x\). Integration and reflection give
\(\int p(x)k(x+u)\,\dd x\le\int p(x)k(x)\,\dd x=K(h)\).
At \(h=0\), use \(k\le1=K(0)\). Hence
\[
 \E C_{ij}^2\le K(h)\E\Delta_{ij}^2 .
\]

For \(j\ne i\), reversing the incident bond Gaussians exchanges the two pinned measures. Thus \(\Delta_{ij}\) has conditional mean zero in that row. For \(k\ne i\), differentiation in the standard Gaussian \(g_{ik}\) gives
\[
 \partial_{g_{ik}}\Delta_{ij}=\tfrac12 b_{ik}(C^+_{kj}+C^-_{kj}).
\]
The Gaussian Poincaré inequality in these coordinates alone, followed by convexity of the square and then averaging, gives
\[
 \E\Delta_{ij}^2\le\sum_{k\ne i} b_{ik}^2
       \frac{\E(C^+_{kj})^2+\E(C^-_{kj})^2}{2}.
\]
This estimate includes bonds to spins already pinned. Their covariances vanish.

Suppose \(DK(h)<1\) and set \(B=K(h)/(1-DK(h))\).
Induct on the number of free spins to show \(\sum_j \E C_{ij}^2\le B\) for every \(i\). There is nothing to prove if no spin is free. Otherwise, when \(i\) is free the two further pinnings have one fewer free spin. Summing over \(j\) and including \(\Delta_{ii}=1\) yields
\[
 \sum_j\E C_{ij}^2\le K(h)(1+DB)=B.
\]
With all spins free, averaging in \(i\) gives \(\chi_N\le B\). Take \(D=\beta^2S_\infty\) using \eqref{eq:row} to prove \eqref{eq:chi}.
\finishproof{Lemma~\ref{lem:pin}}

\section{Lemmas for Theorem \ref{thm:rate}}\label{app:three}
We use the notation of Section~\ref{sec:rate}.

\beginproof{Lemma~\ref{lem:density}}
\paragraph{Increasing the field.}
Increase the field amplitude in the exponent from \(h=\beta H\) to \(h_{\rm aux}=(1+2S)\beta(1+H)\). Denote by \(p(y)\) the expected log partition function per spin at amplitude \(y\), and by \(t(y)\) its mean disagreement density. The inequality \eqref{sp:tangent}, applied in both directions, gives
\[
 (h_{\rm aux}^2-h^2)t(h_{\rm aux})\le p(h_{\rm aux})-p(h)\le(h_{\rm aux}^2-h^2)t(h).
\]
The tangent coefficient is the sum of the one-site disagreement probabilities divided by \(N\). This argument applies also at \(h=0\). Thus it suffices to give a lower bound at \(h_{\rm aux}\).

\paragraph{A sign-reversal estimate.}
At site \(i\), let \(Z_\pm\) be the pinned sums with the site field removed, as in the proof of Lemma~\ref{lem:pin}, and put
\[
 f(g)=\frac{\log Z_- -\log Z_+}{2h_{\rm aux}}.
\]
It is independent of \(z_i\). Let \(J\) consist of all incident bond coordinates and the site coordinate \(z_i\). For \(A\subseteq J\), let \(g^A\) reverse the signs on \(A\).
Flipping spin \(i\) exchanges the two pinned sums under row reversal, so \(f(g^J)=-f(g)\).
Write \(b_e=\beta\sqrt{v_e}\) on bonds and \(b_e=h_{\rm aux}\) on the site coordinate.
Reversing one coordinate changes every exponent in either sum by at most \(2b_e|g_e|\). Comparing the sums term by term gives
\[
 |f(g)-f(g^{\{e\}})|\le 2b_e|g_e|/h_{\rm aux}.
\]
Define \(D_A(g)=(f(g)-f(g^A))^2\). For \(e\notin A\), expand the square of \(f(g)+f(g^{A\cup\{e\}})-f(g^A)-f(g^{\{e\}})\) to get
\[
 D_{A\cup\{e\}}(g)+D_{A\cup\{e\}}(g^{\{e\}})
 \le D_A(g)+D_A(g^{\{e\}})+D_{\{e\}}(g)+D_{\{e\}}(g^A).
\]
All sign changes preserve the Gaussian law. Averaging this inequality and iterating yields
\[
 4\E f^2=\E D_J\le\sum_{e\in J}\E D_{\{e\}}
 \le4\frac{h_{\rm aux}^2+\beta^2 S}{h_{\rm aux}^2}.
\]
The incident bond variance \(B_i=\sum_{j\ne i}b_{ij}^2\) satisfies \(B_i\le\beta^2 S\le h_{\rm aux}^2/2\). In particular \(\E f^2\le3^2/2\), so \(\Prob(|f|\le3)\ge1/2\).

\paragraph{A one-sided interval.}
The probability of disagreement at \(i\) conditional on the disorder is
\[
 \frac{2}{(\exp(y)+\exp(-y))^2},\qquad y=h_{\rm aux}(z_i-f).
\]
On the event \(|f|\le3\), integrate over \(f\le z_i\le f+1/h_{\rm aux}\). Since \(h_{\rm aux}\ge1\), this interval lies in \([-4,4]\), and \(0\le y\le1\). The interval contributes at least \(u_*/h_{\rm aux}\). Averaging over the other coordinates at amplitude \(h_{\rm aux}\) gives
\[
 \E_{*,h_{\rm aux}} D_i^{12}\ge \frac{u_*}{2h_{\rm aux}}
 \ge \left(1-\frac{B_i}{h_{\rm aux}^2}\right)\frac{u_*}{2h_{\rm aux}}
 \ge \frac{u_*}{4h_{\rm aux}}.
\]
Average over the sites and use \(t(h)\ge t(h_{\rm aux})\) to obtain \eqref{eq:activity}.
\finishproof{Lemma~\ref{lem:density}}
\beginproof{Lemma~\ref{lem:types}}
We claim that
\[
 Y\ge\frac{r^2}{16}-4\sum_{1\le i<j\le3}(n_{ij}-r)^2 .
\]
If one deviation exceeds \(r/8\) in absolute value, the right side is negative. Otherwise \(E_{12}\) holds and \(n_{ij}=|A_i|+|A_j|\) gives
\(2|A_1|=n_{12}+n_{13}-n_{23}\ge5r/8\), and likewise for \(|A_2|\). Thus both counts are at least \(r/4\). The three pairs have the same marginal, so
\[
 \Es Y\ge r^2/16-3L^2 V_L^{\rm loc}.
\]
In particular \(V_L^{\rm loc}\le t^2/192\) implies \(\Es Y\ge r^2/32\).
\finishproof{Lemma~\ref{lem:types}}
\beginproof{Lemma~\ref{lem:test}}
Define
\[
 \mathcal E=\ind_{E_{12}}\sum_{\substack{i<j\\i,j\in B}}
 (w/b_{ij})g_{ij}\sigma_i^1\sigma_j^1 D_i^{12} D_j^{12}.
\]
The cutoff and spin test are fixed when differentiating the Gibbs weights. With \(\tau_i^{rs}=\sigma_i^r\sigma_i^s\), integration by parts in \(g_{ij}\) cancels \(b_{ij}\) and produces
\[
 1+\tau_i^{12}\tau_j^{12}-2\tau_i^{13}\tau_j^{13}.
\]
If both sites are disagreements of replicas 1 and 2, this equals four when one site belongs to \(A_1\) and the other to \(A_2\), and zero otherwise. Counting each unordered pair once yields
\[
 \Es\mathcal E=4w\,\Es Y\ge w r^2/8
 \qquad\text{if }V_L^{\rm loc}\le t^2/192 .
\]

\paragraph{An exponential sum over patterns.}
For a deterministic pattern \(a\in\{0,-1,1\}^B\), put
\[
 j_a=\sum_{i\in B}a_i^2,\quad
 X_a=\sum_{\substack{i<j\\i,j\in B}}\frac w{b_{ij}}a_i a_j g_{ij},
 \qquad v_a=\E X_a^2\le j_a^2.
\]
The random pattern \(a_i=\ind_{E_{12}}\sigma_i^1 D_i^{12}\) has \(j_a\le2r\) and \(X_a=\mathcal E\).
For every real \(\theta\) use the positive sum
\[
 Z_\theta(g)=\sum_a\exp\!\left(\theta X_a-\theta^2 v_a/2-2r+j_a\log t\right).
\]
For each fixed pattern the Gaussian exponential moment cancels the variance term. Summing the three choices per site gives
\[
 \E Z_\theta=\exp(-2r)(1+2t)^L\le1.
\]
The selected pattern contributes a single term to the sum. Applying \(x\le\exp(x)\) to its exponent and using \(\log t\le0\) gives, pointwise,
\[
 \theta\mathcal E\le2(1-\log t)r+2\theta^2r^2+Z_\theta(g).
\]
Taking the joint expectation preserves the bound on \(Z_\theta\), since the disorder marginal is unchanged. Therefore
\[
 \theta\Es\mathcal E\le1+2(1-\log t)r+2\theta^2r^2 .
\]
Take \(\theta=w/32\). The lower bound on \(\Es\mathcal E\) yields
\(w^2r^2/512\le1+2(1-\log t)r\). When \(r\ge1\), the right side is at most \(3(1-\log t)r\). We have proved
\[
 V_L^{\rm loc}\le t^2/192,\quad tL\ge1\quad\Longrightarrow\quad w^2tL\le1536(1-\log t),
\]
which is \eqref{eq:minority}.
The first hypothesis supplies the lower bound on \(\Es\mathcal E\).
The second absorbs the additive \(1\) in the exponential estimate.
\finishproof{Lemma~\ref{lem:test}}

\section{Side results at fixed positive field}\label{app:field}
In this appendix $T$ and $H$ are fixed, and $H>0$. We obtain some identities for the overlap. They hold at any temperature, with the exception of the last part, where we use Theorem~\ref{thm:dense}.

\subsection{The variance of the signed overlap}
We use the abbreviations
\[
 V=V_N,\qquad M=\av q,\qquad
 S_0=\Var_{\rm dis} M,\qquad Q=\chi_N/N.
\]
At every fixed \(T,H>0\),
\begin{equation}\label{eq:thirds}
 S_0=\tfrac13 V+o(1),\qquad
 \E\Var_{\rm th}q=\tfrac23 V+o(1),\qquad
 Q=\tfrac13 V+o(1).
\end{equation}
The errors are additive. No lower bound on \(V\) is needed here.

\paragraph{The field observable.}
For a replica with index \(a\), write \(X_a=\sum_i z_i\sigma_i^a\). As in the proof of \eqref{eq:BLpair}, the conditional mean of \(X_1\) given the first spin configuration is constant by gauge symmetry. At fixed configuration the squared norm of the gradient is \(N\). The conditional Hessian is at least the identity, so \eqref{sp:BL} gives \(\Var_* X_1\le N\).
Gaussian integration by parts in \(z_i\) gives \(\Es X_1=hN(1-\bar{q}_N)\). Consequently
\begin{equation}\label{eq:fieldceil}
 1-\bar{q}_N\le\frac{\E|z|}h=\sqrt{\frac2\pi}\,\frac TH,\qquad
 V\le1-\bar{q}_N^2\le2(1-\bar{q}_N).
\end{equation}
Indeed, \(z_i\sigma_i^1\le|z_i|\), and integrating \(2z\exp(-z^2/2)/\sqrt{2\pi}\) over the positive half-line gives \(\sqrt{2/\pi}\).

\paragraph{Two exact moment identities.}
Use the two abbreviations \(a=\Es q_{12}q_{13}\) and \(d=\E M^2=S_0+\bar{q}_N^2\) temporarily. Conditional independence gives \(a=\Es Z_S^2\) with \(S=\boldsymbol{\sigma}^1\). Expanding the covariance matrix as in the previous calculation gives \(Q=u_N-2a+d\).
For a spin test \(G\) on \(n\) replicas, independent of the disorder as a function of its arguments, integration by parts gives
\[
 \Es[G X_i]=hN\,\Es\!\left[
   G\left(1+\sum_{\substack{1\le j\le n\\ j\ne i}}q_{ij}-nq_{i,n+1}\right)\right].
\]
The term 1 comes from the numerator of replica \(i\), the sum from the other numerators and the final term from \(Z^{-n}\). In particular,
\[
 \Es[X_1q_{12}]=hN(\bar{q}_N+u_N-2a)=hN(\bar{q}_N+Q-d).
\]
To evaluate \(\Es X_1^2\), integrate by parts in the first factor of
\(\sum_{i,j}z_i z_j\av{\sigma_i\sigma_j}\).
Differentiating \(z_j\) contributes \(N\). The derivative of the Gibbs expectation is \(h(m_j-m_i\av{\sigma_i\sigma_j})\). Thus
\[
 \Es X_1^2=N+hN\big(\Es X_1-\Es[X_1 q_{12}]\big),\qquad
 \Var_* X_1=N+h^2N^2(S_0-Q).
\]
For the mixed moment use \(G=q_{23}\) and the first replica as distinguished index. Conditional independence identifies \(\Es[X_1 q_{23}]=\Es[X_1 M]\), hence
\[
 \Es[X_1 M]=hN(\bar{q}_N+2a-3d),\qquad
 \Cov_*(X_1,M)=hN(V-Q-2S_0).
\]
Let \(e=1/(h^2N)\). The variance bound for \(X_1\) and Cauchy-Schwarz give
\[
 0\le Q-S_0\le e,\qquad (V-Q-2S_0)^2\le e S_0.
\]
Since \(S_0\le4\), squaring \(V-3S_0=(V-Q-2S_0)+(Q-S_0)\) gives
\[
 (V-3S_0)^2\le8e+2e^2 .
\]
This proves the first and third assertions of \eqref{eq:thirds}. The middle assertion follows by subtracting \(S_0\) from \(V\).

\paragraph{The linear field identity.}
For later use, center the general integration by parts formula at \(\Es X_i=hN(1-\bar{q}_N)\).
If \(|G|\le1\), the absolute value of \(\Es[G(X_i-\Es X_i)]\) is at most \(\sqrt N\) by Cauchy-Schwarz. This proves the finite-volume linear Ghirlanda-Guerra estimate~\cite{G96,GG},
\begin{equation}\label{eq:GG}
 \left|n\Es[G q_{i,n+1}]-\bar{q}_N\Es G-
 \sum_{\substack{1\le j\le n\\ j\ne i}}\Es[G q_{ij}]\right|\le\frac1{h\sqrt N}.
\end{equation}

\subsection{Separating the two variances of the magnitude}
Let \(A=|q|\). Use the same \(S_0,V,e\) as above, and write
\[
 \begin{aligned}
 C_A&=\Cov_*(A,q),& D_A&=\Cov_{\rm dis}(\av A,\av q),\\
 M_A&=\Var_{\rm dis}\av A,&
 \mathcal T_N&=\E\Var_{\rm th} A.
 \end{aligned}
\]
Since \(0\le1-A\le1-q\),
\[
 C_A=\Es[(1-A)(1-q)]-\Es(1-A)(1-\bar{q}_N)
 \ge \Var_* A-(1-\bar{q}_N)^2.
\]

For any pair observable \(F=F(\boldsymbol{\sigma}^1,\boldsymbol{\sigma}^2)\) with \(|F|\le1\), let
\(P=\Es[F(q_{13}+q_{23})]\). Average \eqref{eq:GG} at \(n=2\) over distinguished indices 1 and 2, using \(G=F\). At \(n=3\) take the same \(G\) and distinguish index 3. This gives
\[
 |P-\bar{q}_N\Es F-\Es[Fq_{12}]|\le\sqrt e,\qquad
 |3\Es[F q_{34}]-\bar{q}_N\Es F-P|\le\sqrt e.
\]
Adding the expressions inside the absolute values cancels \(P\).
For \(F=A\) the result is \(|C_A-3D_A|\le 2\sqrt e\), because \(q_{34}\) and \(F\) are independent at fixed disorder.

The averaged conditional covariance equals \(C_A-D_A\). Apply Cauchy-Schwarz separately to the disorder and conditional covariances to obtain
\[
 D_A^2\le M_A S_0,\qquad
 (C_A-D_A)^2\le\mathcal T_N(V-S_0).
\]
To control the error before any division by \(V\), put
\[
 \delta=2\sqrt e,\qquad r=\sqrt{8e+2e^2},\qquad
 E_N=24\delta+12r .
\]
The crude bounds \(V\le4\) and \(M_A+\mathcal T_N\le4\) imply \(|D_A|,|C_A-D_A|\le4\) and \(|C_A|\le8\). Factoring the differences of squares gives
\[
 \begin{aligned}
 C_A^2&\le9D_A^2+24\delta,\\
 4C_A^2&\le9(C_A-D_A)^2+28\delta .
 \end{aligned}
\]
Indeed each difference of the unsquared quantities has absolute value at most \(\delta\), and the sums have absolute values at most 24 and 28.
Use \(3S_0\le V+r\) in the first line and \(3(V-S_0)\le2V+r\) in the second. It follows that
\[
 C_A^2\le3VM_A+E_N,\qquad
 2C_A^2\le3V\mathcal T_N+E_N.
\]
When \(\liminf_N V_N>0\), choose \(v>0\) with \(V_N\ge v\) eventually. At fixed \(h>0\) the common error \(\varepsilon_N=E_N/(3v)\) tends to zero, so eventually
\begin{equation}\label{eq:parts}
 \Var_{\rm dis}\av A\ge\frac{C_A^2}{3V_N}-\varepsilon_N,\qquad
 \mathcal T_N\ge\frac{2C_A^2}{3V_N}-\varepsilon_N .
\end{equation}

\paragraph{Low temperature at a fixed positive field.}
Write \(z=\sqrt{2/\pi}/H\). Given \(W_N\ge aT\), \(\Var_* A\le CT\), equations \eqref{eq:fieldceil} and the preceding estimates give
\[
 V_N\le2zT,\qquad C_A\ge aT/4-z^2T^2\ge aT/8
 \quad\text{for }T\le a/(8z^2).
\]
For each such \(T\), choose \(N\) large enough that \(E_N\le a^2 T^2/128\).
Then both \(M_A\) and \(\mathcal T_N\) are at least \(a^2 T/(768z)\), and each is at most \(CT\). This establishes order \(T\) for the two contributions separately.

\section{The sign alone cannot fluctuate in a field}\label{app:sign}

If \(q^2\) were sharply concentrated near \(r^2\) while \(q\) still fluctuated, the two possible signs of \(r\) would have to account for the fluctuations. The field identity would let us construct arbitrarily many replicas with mutually negative overlaps. This is incompatible with the positivity of their Gram matrix. We make the argument quantitative at finite volume.

\paragraph{Finite-volume implication.}
For every \(v>0\) there is \(\eta>0\), depending only on \(v\), such that
\[
 V_N\ge v,\qquad h>0,\qquad \frac1{h\sqrt N}\le\eta
 \quad\Longrightarrow\quad W_N\ge\eta .
\]
In particular, at every fixed \(T,H>0\),
\begin{equation}\label{eq:thermal}
 \liminf_N V_N>0\quad\Longrightarrow\quad
 \liminf_N\E\Var_{\rm th}(q^2)>0,\qquad
 \liminf_N\mathcal T_N>0 .
\end{equation}

\beginproof{\eqref{eq:thermal}}

Put \(r=\sqrt{u_N}\) and \(e_N=1/(h\sqrt N)\). Then
\(0\le \bar{q}_N\le r\le1\) and \((r-\bar{q}_N)(r+\bar{q}_N)=V_N\ge v\), so \(r-\bar{q}_N\ge v/2\).
For a tolerance \(s>0\), let
\[
 E_n=\{q_{ij}\le s-r\text{ for all }1\le i<j\le n\},\qquad
 P_n=\Prob_*(E_n).
\]
In particular \(P_1=1\). Introduce the nonnegative cost
\[
 D(x)=x+r+s+\frac{2}{s^4}(x^2-r^2)^2,\qquad -1\le x\le1.
\]
It satisfies \(D(x)\ge2r\) when \(x>s-r\). Indeed, if \(|x+r|<s\) then \(D(x)\ge0\) and \(x<s-r\). If \(|x-r|<s\) then \(D(x)\ge2r\). Outside these intervals \(|x^2-r^2|\ge s^2\), so the last term is at least two and again \(D(x)\ge2r\).

With \(X_i=q_{i,n+1}\), on \(E_n\setminus E_{n+1}\) at least one \(X_i\) exceeds \(s-r\). Hence
\[
 2r(P_n-P_{n+1})\le
 \sum_{i=1}^n\Es[\ind_{E_n}(X_i+r+s)]+\frac{2n}{s^4}W_N .
\]
Here we dropped the event indicator in the nonnegative quadratic error and used the common pair marginal.
Apply \eqref{eq:GG} with \(G=\ind_{E_n}\) and replica \(i\) distinguished. On \(E_n\) each of the \(n-1\) old overlaps with \(i\) is at most \(s-r\). Consequently
\[
 n\Es[\ind_{E_n} X_i]\le [\bar{q}_N+(n-1)(s-r)]P_n+e_N .
\]
Sum in \(i\), divide by \(n\), and substitute to obtain
\begin{equation}\label{eq:negative-growth}
 [r-\bar{q}_N-(2n-1)s]P_n\le 2rP_{n+1}+\frac{2n}{s^4}W_N+e_N .
\end{equation}

Choose an integer \(m>4/v\) and fix \(s=v/[8(m+1)]\). For \(n\le m\) the coefficient on the left of \eqref{eq:negative-growth} is at least \(v/4\). Set \(d_1=1\), \(d_{n+1}=vd_n/16\) and
\[
 \eta=\min\left\{1,\ \min_{1\le n\le m}
       \frac{vd_n}{8(1+2n/s^4)}\right\}>0 .
\]
If both \(W_N\) and \(e_N\) are at most \(\eta\), induction gives \(P_n\ge d_n\) up to \(n=m+1\). Indeed the sum of the two error terms is at most \(vd_n/8\), and \(r\le1\). Yet \(r-s\ge v/4\), so on \(E_{m+1}\)
\[
 0\le\frac1N\left\|\sum_{i=1}^{m+1}\boldsymbol{\sigma}^i\right\|^2
   =\sum_{i,j=1}^{m+1}q_{ij}
   \le(m+1)[1-m(r-s)]<0 .
\]
This contradiction proves the finite-volume assertion.

Finally take \(0<v<\liminf_N V_N\). At fixed \(h=\beta H>0\), the error \(e_N\) tends to zero and we obtain \(W_N\ge\eta\) eventually. By \eqref{eq:BLpair} applied to \(q^2\) and to \(|q|\) we have
\(W_N\le2\E\Var_{\rm th}(q^2)\) and \(W_N\le8\mathcal T_N\). This proves \eqref{eq:thermal}.
\finishproof{\eqref{eq:thermal}}

\section{An example for \texorpdfstring{$\rho>4/3$}{rho above 4/3}}\label{app:example}

Take \(\rho=3/2\) and a window of \(k\) neighboring pairs. Suppose that groups of more than \(k^x\) marks account for a fixed fraction of the expected number of marks. At fixed field they contribute at least a constant times \(Tk^{x-1}\) to the mean square of the fraction of marked pairs. The spatial comparison costs at most a constant times \(Tk^{-1/4}\). To dominate this error we need \(x>3/4\).

Starting from \(\theta_0=-1/8\), the induction in the proof of Lemma~\ref{lem:groups} uses \(x_j=1-(3/4)^j\) for \(j\ge1\). Its first five exponents are
\[
 x_1=\frac14,\qquad x_2=\frac7{16},\qquad x_3=\frac{37}{64},\qquad
 x_4=\frac{175}{256},\qquad x_5=\frac{781}{1024}.
\]
The fifth step is the first to cross the threshold. Since \(x_5-3/4=13/1024\), the ratio of the two powers grows only as \(k^{13/1024}\). This slow growth explains why the proof gives little guidance on simulation sizes.

\newcommand{\refdoi}[2]{\href{https://doi.org/#1}{#2}}

\end{document}